\documentclass[11pt,letterpaper]{article}
\usepackage[margin=1in]{geometry}
\usepackage[T1]{fontenc}
\usepackage{lmodern}
\usepackage{amsmath,amssymb,amsthm,mathtools}
\usepackage{booktabs,array,microtype}
\usepackage[numbers,sort&compress]{natbib}
\usepackage{xcolor}
\definecolor{inkblue}{RGB}{22,57,94}
\usepackage[colorlinks=true,linkcolor=inkblue,citecolor=inkblue,urlcolor=inkblue]{hyperref}
\usepackage{bookmark}
\newcommand{\E}{\mathbb E}
\newcommand{\one}{\mathbf 1}
\numberwithin{equation}{section}
\newtheorem{theorem}{Theorem}[section]
\newtheorem{lemma}[theorem]{Lemma}
\newtheorem{proposition}[theorem]{Proposition}
\newtheorem{corollary}[theorem]{Corollary}
\theoremstyle{definition}

\theoremstyle{remark}

\newcommand{\1}{\mathbf 1}
\DeclareMathOperator{\diag}{diag}
\newcommand{\Prob}{\mathbb P}

\hypersetup{pdftitle={Near-Tight Bounds for Symmetric Rendezvous on the Line Refute the 4.25 Conjecture},
 pdfauthor={Steve Alpern, Donglei Du, Qiaoming Han, Pierre Leone},
 pdfsubject={Certified upper and lower bounds for symmetric line rendezvous},
 pdfkeywords={rendezvous search, random walks, common strategy, common orientation}}
\title{Near-Tight Bounds for Symmetric Rendezvous\\on the Line Refute the 4.25 Conjecture}
\author{Steve Alpern\thanks{\raggedright Warwick Business School, University of Warwick,
Coventry CV4 7AL, United Kingdom. E-mail \texttt{Steve.Alpern@wbs.ac.uk}}
\and Donglei Du\thanks{\raggedright Faculty of Management, University of New Brunswick,
Fredericton, NB E3B 5A3, Canada. E-mail \texttt{ddu@unb.ca}}
\and Qiaoming Han\thanks{\raggedright Department of Finance, Wenzhou Business College,
Wenzhou, Zhejiang 325035, China. E-mail \texttt{qmhan@wzbc.edu.cn}}
\and Pierre Leone\thanks{\raggedright Department of Computer Science, University of Geneva,
Battelle B\^at.\ A, Route de Drize 7, 1227 Geneva, Switzerland.
E-mail \texttt{Pierre.Leone@unige.ch}}}

\date{3 January 2027}
\begin{document}
\maketitle
\begin{abstract}
Two players start two units apart on a line, move at speed at most
one and have no common orientation. They use independent copies of
the same randomized strategy. We prove that the minimum expected
meeting time satisfies
\[
  4.250667497310039018059448<V<4.250668436416054858561720.
\]
The interval has width less than $9.392\cdot10^{-7}$ and excludes
the conjectured value $17/4$ of Han, Du, Vera and Zuluaga.
We obtain the lower bound by retaining quadratic remainders in a
tree of private histories and imposing the equal-cost conditions
of an optimal law. For the upper bound we specify a common law on 47-step words,
continue it using private histories and bound the remaining time
by a potential on the ordered pairs that have yet to meet.
Every optimal path law uses unit-speed walks with turns only at
integer times. Up to reflection, the same seventeen eight-step
walks occur with positive probability in every optimal law.
We also relate directed and undirected rendezvous. At a time
cap of $11.95$, a common orientation reduces the minimum expected
capped time even when the first move must be fair.
\end{abstract}

\section{Introduction}\label{sec:intro}

In the symmetric rendezvous problem of \citet{Alpern1995}, two players
know their initial distance and have no common orientation. They start
simultaneously and observe only whether they have met. Each uses an
independent copy of one rule, with arbitrary private memory. Let $T$ be
the first meeting time. At distance two and speed at most one let $V$
be the infimum of $\E T$. Scaling gives $aV/(2v)$ at distance $a>0$
and speed bound $v>0$.

\citet{HanEtAl2008} showed that it suffices to consider walks
turning at integer times. They conjectured $V=17/4$.

\begin{theorem}[Ordinary game, computer-assisted]\label{thm:sharp}
With independent draws from one law and unlimited private memory,
\[
 \boxed{4.250667497310039018059448<V<4.250668436416054858561720.}
\]
The strategy of Section~\ref{sec:response} has mean less than the
right endpoint.
\end{theorem}

The distance from $17/4$ exceeds 710 times the width of this
interval. The relative excess of the displayed strategy over the
optimum is less than $0.0000221\%$. To establish the lower
bound we first restrict the support at eight moves by finite-clock
comparisons. We then use equal-cost conditions for a minimizer of
the ordinary expectation. These conditions
couple the probabilities at different histories. The upper
strategy uses only private choices.

\begin{theorem}[Optimal openings]\label{thm:heads}
Absorb the direction of the first move into the private orientation.
Encode $+$ by $0$ and $-$ by $1$, with the first bit most significant.
The eight-step words of positive probability for every optimal
canonical walk law are exactly
\[
 61,62,63,\quad 91,92,93,94,\quad
 102,103,105,106,107,108,\quad 112,113,114,120.
\]
This also holds for optimal canonical walk laws with any integer cap
$H\ge138$.
\end{theorem}

For example, a player who repeats the first direction must reverse
on move three and keep that new direction on move four. The theorem
determines which choices require randomization through move eight.
It leaves their probabilities open. We also prove that after
$010110110$ the next two bits must be $11$ whenever this history
occurs. These conclusions concern an optimizer. We do not assume
that the strategy of Section~\ref{sec:response} is optimal.

\subsection{Related work}

\citet{Alpern2002} discusses compactness and lower semicontinuity in
symmetric rendezvous on compact search spaces. Here the line is
unbounded. We prove attainment directly by convergence of the
probabilities of finite histories. The revealed-information method
of \citet{Alpern2007} bounds a continuation by giving players more
information. \citet{HanEtAl2008} use a continuation game with a
common orientation.

Related work includes variable-length patterns
\citep{Uthaisombut2006}, computational lower bounds
\citep{VanBerkum2015} and the formalization recorded by
\citet{Tanaka2026}. We use the retracing device of
\citet{BraunWierman2019}.

\citet{Georgiou2026} independently studied symmetric rendezvous on the line.

\paragraph{Organization.}
Section~\ref{sec:model} proves that every optimal path law is
concentrated on grid walks. Section~\ref{sec:methods} explains the
computational method. Section~\ref{sec:response} proves the upper
bound. Sections~\ref{sec:directed-input}--\ref{sec:finish} develop
the conditional cost estimates and prove the restrictions on
optimal histories. Section~\ref{sec:sharpening} completes the proof of Theorem~\ref{thm:sharp}.
Section~\ref{sec:finite-compass} relates directed and undirected
rendezvous, solves the directed game at caps six and nine, and
proves that a common orientation helps at cap $11.95$ even with
a fair first move.
Appendix~\ref{app:nine-arithmetic} gives the cap-nine arithmetic.
Appendix~\ref{app:fair-arithmetic} identifies the prefixes responsible
for the fair-start saving.
Section~\ref{sec:reproducibility} gives the verification procedure.
Appendices~\ref{sec:value}--\ref{sec:integral} give a separate
series representation, its error estimate and a characterization
of optimal decisions. The enumeration in that representation is
too costly for the numerical enclosure.

\section{From private paths to walks}\label{sec:model}

The starting positions are $0$ and $2$, and the players start at the
same time. An admissible displacement is a function $x$ on $[0,\infty)$
with $x(0)=0$ and $|x(t)-x(u)|\le |t-u|$. Give this space the Borel
sets for uniform convergence on compact intervals. Each player can
sample in advance all private decisions along the hypothetical history
of no meeting, because the only new observation is whether play has
ended. A policy is therefore a probability law $\mu$ on displacements.
For independent $X,Y$ with law $\mu$ and independent fair signs $s,r$,
also independent of the paths, put
\[
 T=\inf\{t\ge0:sX(t)-rY(t)=2\},\quad
 J(\mu)=\mathbb E T,\quad V=\inf_\mu J(\mu),
\]
where the infimum of the empty set is infinity. The signs describe
the two private orientations. The players have no shared random seed.

\begin{lemma}[Grid reduction, {\citealp{HanEtAl2008}}]\label{lem:grid}
There is a single measurable transformation to unit-speed walks
turning only at integer times which weakly decreases $T$ for every
pair of paths and every pair of signs.
\end{lemma}
\begin{proof}
For one path $x$, the two coordinates $(t+x(t))/2$ and $(t-x(t))/2$
are continuous and nondecreasing. Record the successive pairs of
integer parts. At a simultaneous increment insert a horizontal step
before the vertical one. This lattice path visits every recorded
vertex. After $m$ steps its coordinates sum to $m$, and their
difference is the desired walk at time $m$. Interpolate linearly.
The crossing times of integer levels are Borel functions, and
their order with this fixed tie rule determines every finite word.

Reflection swaps the two coordinates and translation by two adds
$(1,-1)$. Both preserve the property of visiting every pair of
integer parts, regardless of the intermediate choice at a tie.
At an original meeting at time $t$ and position $z$, both physical
walks thus visit
$(\lfloor(t+z)/2\rfloor,\lfloor(t-z)/2\rfloor)$.
The sum of these coordinates is the same time for both and is at
most $t$. The transformation acts separately on private paths.
\end{proof}

A \emph{grid walk} is a path with slope $+1$ or $-1$ on each
interval $[j,j+1]$ for integers $j\ge0$. For a grid walk absorb its first step into its fair orientation.
The resulting word begins with $+$ and its orientation remains
independent and fair. We call the word with this first sign
\emph{canonical}. A tick means one unit of time. Write $X_u(t)$ for the cumulative displacement
of a word $u$. Signed gaps at integer times are even and their
increments belong to $\{-2,0,2\}$. Consequently the first meeting
occurs at an integer time. A prefix cylinder is the set of all
words with a specified initial segment. Cylinder probabilities
define the law on the compact canonical space
$\Omega=\{+\}\times\{+,-\}^{\mathbb N}$.

For a common law $\mu$ on $\Omega$ let
\[
 s_j(\mu)=\Prob_\mu(T>j),\qquad
 a_h(\mu)=\mathbb E_\mu(T\wedge h)=\sum_{j=0}^{h-1}s_j(\mu),
 \qquad A_h=\min_\mu a_h(\mu).
\]
Here the subscript always means independent private play. The cap
$h$ uses only the first $h-1$ moves. Each $a_h$ is a continuous
quadratic function of finitely many cylinder probabilities. To see attainment directly,
choose a minimizing sequence of grid laws. Pass to a diagonal
subsequence along which every cylinder mass converges. In the limit
the root still has mass one and the two child masses sum to the
parent mass. These numbers specify a law. Call a history \emph{occupied} if its cylinder has positive mass,
and \emph{null} otherwise. At each occupied history
choose the next sign by dividing the child masses by the parent
mass, using fresh private randomness. Make arbitrary choices at null
histories. Induction on length recovers every prescribed mass.
For each fixed $h$ continuity gives $a_h\le V$ for the limiting law.
Monotone convergence gives $J=\sup_h a_h\le V$, hence equality.
This proves attainment for the original paths. A \emph{behavioural
strategy} uses a fresh private randomization conditional on the
player's own history. The construction implements any distribution
over complete words in this form. Conversely sampling the successive
decisions in advance gives the same cylinder masses, hence the same
meeting law against every independent opponent.

\paragraph{A fallback of mean six.}
Repeat the four moves $(+,-,-,+)$ with a fresh private fair
reflection in every block. In the four signed cases the players
meet at times one and three, each with probability $1/4$, or return
home separately after four moves. The mean $m$ solves
$m=1/4+3/4+(4+m)/2$, so $m=6$.

\subsection{Necessity of integer turning times}

The grid reduction alone permits the possibility that a different
optimal law waits or turns between integers. The next result rules
this out even for the part of the private plan sampled in advance
for play after a hypothetical failure to meet.

\begin{theorem}[Rigidity of optimal paths]\label{thm:rigidity}
Under every optimal law on continuous paths, almost surely the slope
on each interval $[j,j+1]$, $j=0,1,\ldots$, is constant and belongs
to $\{-1,1\}$.
\end{theorem}
\begin{proof}
Couple two optimal paths with their images in Lemma~\ref{lem:grid}.
At their original contact $(T,z)$ the new meeting time $T'$ satisfies
\[
 T'\le\left\lfloor\frac{T+z}{2}\right\rfloor+
       \left\lfloor\frac{T-z}{2}\right\rfloor\le T.
\]
Both means equal the finite optimum. Thus equality holds throughout
almost surely, and both arguments of the floors are integers.

Mark an integer $k\ge0$ on a private path $x$ if $x(k)\in k+2\mathbb Z$.
The preceding equality makes the original first contact a common
mark almost surely, since reflection and translation by two preserve
the marking rule. Replace each path privately by a grid walk passing
through every mark. Between consecutive marks, parity and the speed
bound permit a completion. Choose the first step by a fair coin if
both signs are possible and otherwise use the forced step. Complete
the segment in a fixed order among feasible choices. After a last
mark use independent fair steps. These operations are measurable by
countable tests for marks. The transformed pair meets by its original
contact almost surely.

If any tick can be unmarked with positive probability, take the first
such $j$. Earlier consecutive marks force unit linear motion.
Among the finitely many prefixes through $j-1$, fix one which occurs
together with the omission at $j$ with probability $a>0$. The
displacement over the next tick has absolute value less than one.
If the next mark is at $k>j$, the displacement $d$ over the
$n=k-j+1$ intervening steps has $|d|<n$. Parity gives
$|d|\le n-2$, so both first steps are feasible. This also holds
if there is no next mark.

With probability $a^2/16$ both draws have this prefix and omission,
both physical signs are positive, and the replacements take
respectively $+$ and $-$ at step $j$. The originals cannot meet
before $j$ by the speed bound or at $j$ by the strict displacement
inequalities. The replacements meet at $j$, contradicting
optimality. Thus every tick is marked almost surely. The speed
bound forces linear interpolation between consecutive marks.
\end{proof}

\begin{corollary}[A necessary condition for a turn]\label{cor:turn}
If a positive-probability prefix of an optimal canonical law changes
sign between steps $j$ and $j+1$, then conditional on its first
$j$ steps there is positive probability of first contact at $j$.
\end{corollary}
\begin{proof}
Otherwise replace these two opposite moves by waiting for two ticks
on that cylinder in the common law. The original displacement at every
integer except $j$ is preserved. Almost surely no first contact at $j$
involved an edited player, by the hypothesis and exchangeability.
Every original contact is therefore preserved or preceded. The edited
law is optimal and waits with positive probability, contradicting
Theorem~\ref{thm:rigidity}.
\end{proof}

\paragraph{Directed comparisons.}
In an auxiliary game the players share a positive direction but
their initial order is equally likely either way. Denote its value
by $R_c$. The grid proof applies to either order. In this game,
conditional on the same specified prefix of positive probability
for both players, the past displacements agree. Neither order has
met, separation is two and both orders remain equally likely.
The two suffixes have the same conditional law and are independent,
by conditioning a product on a product event. This is the basis
of the directed price in Section~\ref{sec:directed-input}.

\section{How the bounds are obtained}\label{sec:methods}

The source of the difficulty is already visible in the two parallel
placements. If the programs first differ on move $j$, one order meets
at $j$. In the other order the players are now four units apart.
Each player must choose the same next action against every opposing
program still compatible with noncontact. Giving a separate best
continuation for each pair loses this restriction. Keeping the
complete distribution on long words makes the number of pairs grow
exponentially.

\subsection{Partitioning by a common history}

Partition pairs of hypothetical programs according to their longest
common prefix. At a common prefix of mass $p$ the two draws enter
the corresponding square with probability $p^2$. The child masses
are $p_0,p_1$. If the next signs agree, the square recurs at its
child. On disagreement the two rectangles have total mass $2p_0p_1$.
We lower-bound their costs by computing both orders for several
further moves. We pass a quadratic function of the distribution of
the next nine signs from a child to its parent. The signs in the
overlap are the same private decisions in both calculations.

For example, a transfer $a$ on one pair of parent labels acts on
$(x_0+x_1)(y_0+y_1)$. Subtracting $a$ on each of the four extensions
at the child cancels it exactly. The transfers can have either sign.
After cancellation we require a sum of squares and a matrix with
nonnegative entries. The former is nonnegative for signed vectors.
The latter uses the nonnegativity of the actual masses. Retaining
the squares also bounds the distribution against which any one
occupied prefix must perform. This is how the lower-bound
calculation can determine the opening support.

\subsection{Finding the inequalities}

At a single node, for a trial comparison matrix $B$, seek a positive
semidefinite $Q$ and an entrywise nonnegative $N$ with $B=Q+N$.
A useful numerical iteration alternates reflections in two constraints
on pairs of matrices. Projection onto the two cones discards negative
eigenvalues of $Q$ and negative entries of $N$. Projection onto the
affine constraint adds $(B-Q-N)/2$ to both matrices. Averaging the
result of the successive reflections with the starting pair gives
a Douglas--Rachford step. Scaling rows and columns by the same
positive diagonal allows more accuracy on likely opening words.

For the larger systems one can also work from below the entrywise
limits. Choose a symmetric quadratic form at each node and minimize
their sum on \emph{signed} masses, imposing the parent sums and
root mass one. For fixed parent masses, eliminate sibling differences
from the leaves up. With parent coordinates $u$, differences $v$
and a positive definite block $D$, the identity
\[
 u^\top A u+2u^\top C v+v^\top Dv
 =u^\top(A-CD^{-1}C^\top)u+
 \|D^{1/2}(v+D^{-1}C^\top u)\|^2
\]
gives both a transfer and a square. A subtree held fixed enters
its parent through the first term. This permits repeated joint
adjustments of the opening and selected later histories. We used
a log determinant penalty for nearly singular pivots and decreased
its weight during the search. A signed minimizer need not be a
probability vector. At the end the checker uses only the rounded
factors and transfers and verifies each inequality entry by entry.

\subsection{Choosing the private continuations}

In a parallel placement, join two histories if their players
could still be apart. Mark each surviving order and separation.
A connected component is a set of decisions whose costs must be
evaluated together. Even when two components have the same
orders and gaps, their incoming masses can call for different
decisions. Transferring
Transferring
an entire continuation between such components gives a candidate.
We refit it using the receiving component's masses and compare the
two costs. At later moves we also estimate how neighbouring
histories split and use these estimates to revise the current split.
The search scores guide the choice of a policy. The proof evaluates
the resulting integer decisions independently of the search.

\section{An upper bound from private continuations}\label{sec:response}

Each player keeps the private history after every unsuccessful
move. To evaluate a continuation we track the pairs of histories
that can still be apart, their separations and their masses.

\begin{proposition}[Computer-assisted]\label{prop:response}
An admissible common law has expected meeting time strictly below
\[
 U_*:=4.250668436416054858561720.
\]
\end{proposition}

\paragraph{The private law.}
The numerical witness is specified in
Section~\ref{sec:response-check}. Its first table assigns positive
integer counts $v_w$ summing to $2^{52}$ to 50,614,396 words of
length 47. The encoding is that of Theorem~\ref{thm:heads}.
Class $c(w)$ is determined by the first 40 bits. Initially group
words by their first 24 bits. For 156 of the 8,058 groups,
subdivide by the connected components of the surviving pairs at
time 40, ignoring the directions of the edges. This gives
12,000 classes. A positive integer multiplier $k_c$ is
specified for each class. Put
\[
 m_w=k_{c(w)}v_w,\qquad Z=\sum_w m_w.
\]
Each player independently draws a fair orientation and a word with
probabilities $m_w/Z$. Equivalently, the probability of the next
bit is the fraction of the remaining mass having that bit. The
players draw independently at all later splits too. The pair
calculations below specify probabilities in advance. A player
observes only the player's own choices and whether play continues.

\paragraph{Surviving pairs.}
The calculation checks contact by time seven in the two opposed
orientations for every word pair. For one parallel orientation let
$z_i(s)$ count the ones in the first $s$ bits of history $i$. The
surviving ordered pairs at time $t$ form the partial order
\[
 i\preceq j\ \Longleftrightarrow\
 z_i(s)\ge z_j(s)\quad(0\le s\le t),\qquad
 g_{ij}=1+z_i(t)-z_j(t).
\]
Here $g_{ij}$ is the separation in units of two. The other parallel
orientation interchanges the players. At time 40 every surviving
pair has equal class labels, as verified on the complete table.
Descendants of a pair that has met never return to the calculation.

At time 47 partition the histories into connected components $A$
of this order, again forgetting directions. All words in $A$ have
one multiplier $k_A$. Keep their descendants together even if the
order later disconnects. Within $A$ write $p_i$ for the unscaled
mass of a current history, initially $v_i$, and set
\[
 S=\sum_{i\preceq j}p_ip_j,\qquad
 D=\sum_{i\preceq j}p_ip_jg_{ij},\qquad M=\sum_i p_i^2,\qquad
 r_i=\sum_{j\succ i}p_j-\sum_{j\prec i}p_j .
\]
This component contributes $k_A^2 S/(2Z^2)$ to the probability
of continued play. The factor $1/2$ accounts for both parallel
orientations.

\paragraph{Integer splits.}
Let $\sigma_A$ be the first $t\ge47$ when the mean raw count
per positive history in $A$ is at most $110{,}000$, or 66 if
this has not occurred by then. Until then the two children
receive nonnegative integer counts $x_i,p_i-x_i$ for bits
zero and one, respectively. The rule first
estimates the split from neighbouring counts and gaps. On moves
48 through 56 it corrects that estimate using the provisional
splits of the neighbours. The exact integer formula and
coefficients are part of the witness. Only the ratios $x_i/p_i$
enter the private decisions. On the switch at $\sigma_A$, use
\[
 x_i=\min\{p_i,\max\{0,\lfloor p_i/2+69r_i/260+1/2\rfloor\}\}.
\]
Discard zero counts. All remaining decisions use the following
bound, so the computation need not impose a final meeting time.

\begin{lemma}\label{lem:order-tail}
For any such order and $1<\tau\le\sqrt2$, there is a private
continuation for which the sum of the successive $S$'s, including
the current one, is at most
\[
 2\tau D+\frac{\tau^2}{\tau^2-1}M.
\]
\end{lemma}

\begin{proof}
First put $E=S-M$ and $R=\sum_i p_i|r_i|$. We show $E\le R$.
Otherwise maximize $E-R$ on the probability simplex of an offending
finite order and take a maximizer of smallest support. Restrict
to its positive coordinates. If $r_i=0$, each predecessor $j$
has $r_j\ge p_i+p_j$ by transitivity, and each successor satisfies
the reverse inequality with negative sign. Removing $i$ therefore
decreases $E$ and $R$ equally. Renormalization increases the
positive difference, a contradiction. With all signs fixed locally,
choose a minimal $i$ and a maximal $j$ with $i\prec j$.
Then $r_i>0>r_j$, and the coefficient of $p_ip_j$ in $E-R$ is
$1-\operatorname{sgn}(r_i)+\operatorname{sgn}(r_j)=-1$.
A small transfer between these two entries has quadratic
coefficient $+1$, contradicting maximality.

Replace each vertex by a chain of $N$ equal pieces and preserve
all comparisons between distinct vertices. As $N\to\infty$, the
strict edge mass tends to $E+M/2$. The imbalance sum for vertex
$i$ tends to
\[
 p_i\int_0^1 |r_i+p_i(1-2u)|\,du
 =p_i|r_i|+\tfrac12(p_i-|r_i|)_+^2 .
\]
Thus, with $y_i=|r_i|/p_i$,
\[
 S\le\sum_i p_i^2 f(y_i),\qquad
 f(y)=
 \begin{cases}1+y^2/2,&0\le y\le1,\\ y+1/2,&y\ge1.\end{cases}
\]
These inequalities extend to arbitrary positive masses by
homogeneity.

Set $b=\tau^2/(\tau^2-1)\ge2$. At every subsequent history choose
zero with probability
\[
 q_i=\min\{1,\max\{0,\tfrac12+
                 \tfrac{\tau^2-1}{2\tau}\,r_i/p_i\}\}.
\]
For the next state, denoted by primes, independence gives
\[
 D-D'=\sum_i p_i(q_i-\tfrac12)r_i,\qquad
 M-M'=2\sum_i p_i^2 q_i(1-q_i).
\]
Indeed the expected decrease of the half-gap on edge $(i,j)$ is
$q_i-q_j$, and an edge killed by contact ends at gap zero. Previously
incomparable histories remain incomparable. The two draws on a
diagonal edge split independently, so the sum of the new diagonal
squares is $\sum_i p_i^2(q_i^2+(1-q_i)^2)$.
The contribution to $2\tau(D-D')+b(M-M')$ divided by $p_i^2$
is the maximum of $2\tau y_i z+b(1/2-2z^2)$ over $0\le z\le1/2$.
Up to $y=\sqrt{b(b-1)}$ this maximum is
$b/2+y^2/(2(b-1))$. Its excess over $f(y)$ is
$(b-2)(1-y^2/(b-1))/2$ for $y\le1$ and
$(y-b+1)^2/(2(b-1))$ thereafter. Beyond the clipping point the
excess increases with slope $\tau-1$. Hence
$S\le 2\tau(D-D')+b(M-M')$. Sum over any finite number of
steps, drop the nonnegative final potential, and take the
supremum.
\end{proof}

\begin{proof}[Proof of Proposition~\ref{prop:response}]
Let $N(w,u)$ count the pairs of an initial orientation assignment
and a time $t\in\{0,\ldots,46\}$ for which the walks $w,u$ have
not met by $t$. There are four orientation assignments. Before
the infinite continuations the fourfold unnormalized charge is
\[
 C=\sum_{w,u}m_wm_uN(w,u)
     +2\sum_A k_A^2\sum_{t=47}^{\sigma_A}S_A(t).
\]
The switch tick is included exactly once. Let $D'_A,M'_A$ be
the values immediately after its split. Use the witness parameter
$\tau_A$, an integer multiple of $10^{-6}$ in $(1,\sqrt2]$,
indexed by class and switch time. Lemma~\ref{lem:order-tail}
bounds the remaining contribution by
\[
 R_*=\frac{1}{Z^2}\sum_A k_A^2
 \left(\tau_A D'_A+
       \frac{\tau_A^2 M'_A}{2(\tau_A^2-1)}\right).
\]
The integer calculations give the following outward bounds.
\[
 \begin{aligned}
 C/(4Z^2)&\le 4.250668436269181814731316174,\\
 R_*&\le 0.000000000146873043830403092.
 \end{aligned}
\]
Their sum is strictly below $U_*$. Summing survival probabilities
therefore proves the claimed upper bound on the expectation.
\end{proof}

\section{Quadratic comparisons for a common direction}\label{sec:directed-input}

Write $H$ for an integer cap of at least 138, or infinity. At
infinity put $A_\infty=V$. Fix an attaining canonical law at this
cap. Such a law exists by Section~\ref{sec:model}. We first derive
inequalities valid for \emph{any} law in the directed comparison.
All conditioning below concerns hypothetical full private programs.
It discloses no information to the players.

\paragraph{Costs of a pair of words.}
For two paths starting two units apart, compute their first contact
through $h$ in a specified placement. If there is no contact, charge
$h$ plus half their separation at $h$. This is a lower bound even
if both could be directed towards each other thereafter. It uses
at most $2h+1$ ticks. Write $C_h$ for the matrix of these costs
averaged over the two parallel orders. Its diagonal is $h+1$.
For a symmetric matrix $B$ write $B[x]=x^\top Bx$. Write
$\mathcal J=\one\one^\top$ in the dimension in use.

\subsection{The ten-sign comparison}

Use two separate systems of prices. In the first, keep the actual
signed moves in the common direction. There is one state. In the
second, describe moves relative to the last common move. State
$s\in\{0,\ldots,7\}$ records the three most recent indicators of
a reversal, most recent last. For the next move $b=0$ means
continuation and $b=1$ reversal. The new state is
$f(s,b)=(2s+b)\bmod 8$. The nine remaining signs are complemented
on reversal to express them in the new frame. This merely exchanges
the two parallel orders. With one state, $f=0$ and no complement
is made.

Let $P$ sum over the last bit of ten. Let $E_b$ select the entries
with first bit $b$, remove that bit and apply the specified change
of frame. For a family of nine-sign prices $G$ define
\[
 D_s(G)=\sum_{b=0}^1 E_b^\top G_{f(s,b)}E_b,\qquad
 M_s=C+D_s(G)-P^\top G_sP.
\]
Here $C$ equals $C_{10}$ for different first bits and equals one
for equal first bits. If the first bits agree the conditional
suffixes are independent under the same law, with an unchanged
gap. If they differ we charge the two parallel orders through ten
with favorable completion. Thus if $G$ is a valid continuation
price, $C+D_s(G)$ prices one step of this decomposition.

The stationary data verify the following entrywise inequalities,
using a separate factor $F_s$ for each state,
\begin{equation}\label{eq:stationary}
 M_s-F_sF_s^\top\ \ge\ \sigma\mathcal J.
\end{equation}
For the one-state system with price $G^{\rm c}$ they also verify
\begin{equation}\label{eq:compass}
 G^{\rm c}-c_*\mathcal J\ \ge\ QQ^\top,\qquad c_*=4.25046.
\end{equation}
Here and below the left side is checked against each entry of the
Gram product. Hence the quadratic comparison holds for every
nonnegative mass vector, including vectors of total mass below one.

\subsection{Justification at a finite clock}

\begin{lemma}\label{lem:finite}
The one-state and eight-state quadratic prices lower-bound the
directed continuation with at least 101 and 119 ticks left,
respectively. With 107 ticks left the eight-state price
$G_s-2^{-25}\mathcal J$ is valid.
\end{lemma}
\begin{proof}
Start with $K_s=C_9$. Decrease each entry of $K_s$ to the smaller
of its current value and the minimum over the four last-bit
extensions of
\[
 \frac{5(C+D_s(K))-P^\top G_sP}{4},
\]
rounding down to multiples of $2^{-44}$. The iteration stabilizes
in the supplied verification. It checks
\begin{equation}\label{eq:minor}
 K_s\le C_9,\qquad 5(C+D_s(K))\ge P^\top(4K_s+G_s)P.
\end{equation}
For different first bits, minimizing the ten-step charge over
extensions gives $C_9$. One order has already met, and the next
moves may close the other gap as rapidly as possible.

Let $\rho=4/5$. With $20+j$ ticks remaining the directed mean
dominates the quadratic price
\[
 G_s+\rho^j(K_s-G_s).
\]
For $j=0$ use $K_s\le C_9$. For the induction step split on the
first bit and use the preceding assertion on both agreement
squares. Apply \eqref{eq:stationary} and \eqref{eq:minor} with
weights $1-\rho^j$ and $\rho^j$. This gives the asserted price
at $j+1$. On a final step use \eqref{eq:stationary} alone and
allow an error $\rho^j\delta$ for the two children, where
$\delta=\max_{s,u,v}(G_s-K_s)_{uv}$. Their squared probabilities
sum to at most one. The integer checks give
\[
\begin{array}{lrrr}
\toprule
 &2^{44}\delta&2^{78}\sigma& j\\
\midrule
\text{One state}&84304209483295&31734362550204864&80\\
\text{Eight states}&92983979331465&595600990010752&98\\
\bottomrule
\end{array}
\]
In each row $\rho^j\delta<\sigma$. This proves the two claims at
$21+j$ ticks. In the second row $\rho^{87}\delta<2^{-25}$, giving
the last claim directly at $20+87$. Longer clocks can only
increase the cost.
\end{proof}

In particular the directed mean is at least $c_*$ with 101 ticks
left. All comparisons at earlier common histories can retain their
own Gram terms. The final step used in Lemma~\ref{lem:finite} is
inside the terminal continuation.

\section{Comparisons on a tree of private histories}\label{sec:tree}

Return to the four placements. For an opening of length $h=a+9$
use a set of canonical words and let $x$ be their probabilities.
Its total mass is one. Use $a\in\{4,5,6,8\}$ and the eight-state
system. The symmetric root matrix $B$ is in units of \emph{twice}
the mean. Compute its entries as follows.
\begin{enumerate}
\item Give each of the two opposed contacts weight $1/2$.
On the domains used here both occur by move nine.
\item If the first $a$ moves differ, give each parallel order
weight $1/2$ through $h$ with favorable completion.
\item If these moves agree, add $a$ and the entry of $G_s$
on the two remaining nine-bit words, in the local frame after
move $a$. State $s$ is the last three reversal indicators.
\end{enumerate}
The last contribution is justified in quadratic expectation on
each matching prefix. A price entry need not bound the cost of a
pair of prescribed distinct suffixes.

\paragraph{Splitting a matching square.}
At an expanded prefix $v$ of length $t$ the available labels
specify nine further bits. Extend each by both last bits. Let $x_v$
list the resulting ten-bit masses, \emph{without} division by
the probability of $v$. Its pairs in the common square have product
masses. Let $M_v$ be the appropriate $M_s$ on those ten bits,
expressed in the prefix frame. Adding $M_v[x_v]$ removes the
incoming nine-bit price. It pays for the next tick and both branches
of the split according to Section~\ref{sec:directed-input}.
Expanding descendants repeats this identity. At an unexpanded
matching square use Lemma~\ref{lem:finite}. With $r$ denoting
the root, set $M_r=B$ and $x_r=x$. If no further terminal terms
are needed, this gives
\[
             2a_H(\mu)\ \ge\ \sum_v M_v[x_v].
\]
Here and below $a_\infty=J$. A zero-mass square contributes zero.

\begin{lemma}[Cancellation of transfers]\label{lem:tree}
For each nonroot node $v$ choose a symmetric matrix $T_v$ on its
incoming nine-bit labels. At the parent, insert it on the matching
block for $v$. Let $I_u$ be the sum of the insertions at node $u$.
Let $O_v=P_v^\top T_vP_v$, where $P_v$ sums the two extensions of
each label, and $O_r=0$. If, entrywise,
\begin{equation}\label{eq:tree}
 M_v+I_v-O_v-2\lambda\1_{\{v=r\}}\mathcal J
        \ \ge\ F_v F_v^\top+N_v,\qquad N_v\ge0,
\end{equation}
then every law on this opening domain satisfies
\[
 a_H(\mu)\ge\lambda+
 \tfrac12\sum_v\{\|F_v^\top x_v\|^2+N_v[x_v]\}.
\]
The conclusion also applies with additional valid terminal
corrections inserted once on their matching blocks.
\end{lemma}
\begin{proof}
Test each inequality on $x_v$ and sum. Since $P_vx_v$ is
the corresponding subvector at the parent, each inserted
quadratic cancels its outgoing copy exactly. The root has unit
mass. All other terms on the right are nonnegative. A valid
terminal correction simply replaces the corresponding terminal
price in the preceding decomposition.
\end{proof}

\paragraph{Retaining the remainder.}
The inequalities may have appreciable slack even when the smallest
entry is close to zero. Subtract the Gram product, round the
nonnegative remainder down entrywise to multiples of $2^{-44}$
and add the remainders passed up from expanded children. To pass
a remainder up one level, use the smallest of the four entries
over extensions of each pair of parent labels. This bounds the
sum against all four products of child masses since the two child
masses sum to the parent mass. Thus the root retains a nonnegative
matrix $E$ with contribution $E[x]/2$ in addition to its Gram
term. We use this contribution in the support argument.

\section{Restrictions on minimizers}\label{sec:support}

\subsection{A comparison law for conditional replacements}\label{sec:upper}

The tests in Sections~\ref{sec:change} and~\ref{sec:sharpening}
use a fixed continuation after specified prefixes. They require
bounds on the costs from individual pairs of states, including
pairs with different starting positions. We describe the table
and verify the reference level $U:=4250668911110043857/10^{18}$
used in these tests.

\begin{proposition}\label{prop:strategy}
A common strategy using a finite table and independent private
randomization has mean strictly below $U$.
\end{proposition}

\begin{proof}
Each player draws a fair orientation and, independently, a seven-bit
word from Table~\ref{tab:open}. Use the bit convention of
Theorem~\ref{thm:heads}. After the seven moves enter the state
in the first column of the corresponding triple.
\begin{table}[ht]
\centering\small
\caption{Opening probabilities. Divide each numerator by $2^{52}$.
Leading zeroes count as moves.}\label{tab:open}
\begin{tabular}{@{}rrr@{\qquad}rrr@{}}
\toprule
State & Word & Numerator & State & Word & Numerator\\
\midrule
1&30&314251097364035 & 7&52&242721041667245\\
2&31&726717665975317 & 8&53&384689441547619\\
3&45&271440376529285 & 9&54&234116379442234\\
4&46&484624346978613 &10&56&851561527224887\\
5&47& 89721647140277 &11&57&226774189438242\\
6&51&638068463413912 &12&60& 38913450648830\\
\bottomrule
\end{tabular}
\end{table}
In a positive state read $(a,j,k)$ in the array \texttt{rule} of
\texttt{flat\_plan.npz}. With probability $a/2^{24}$ take $+$ and
enter $j$. Otherwise take $-$ and enter $k$. At zero draw a fresh
orientation and word, without consuming an extra tick. Each draw
is private. The array specifies all $2\,265\,925$ positive states.

\paragraph{First contact or restart.}
Both opposed placements meet by seven for every opening pair.
For the parallel placements orient the line by the common positive
direction and keep the two states in left-to-right order. Let $g$
be half the separation. A pair of bits $(i,j)$ changes $g$ to
$g+i-j$. A zero gap ends play, including on a step that enters
state zero. Starting with all 43 surviving ordered pairs at seven,
traversal of every positive-probability transition finds
$7\,922\,727$ live ordered pairs of positive states. Each has a
unique $g$ in $\{1,2,3\}$. Every surviving visit to zero is
simultaneous and has $g=1$. Thus a restart really does reproduce
the original game. Neither player needs to observe the other's
restart.

Let $c$ be the mean through seven with the clock capped there.
Write $w$ for the unnormalized row of probabilities of live
pairs at seven. Each still live order of a pair with opening
probabilities $p_i,p_j$ contributes $p_i p_j/2$, after combining
the two equivalent orientations. Let $Q$ be the transition matrix
among live positive pairs, and $b$ the column of immediate restart
probabilities. The mean duration $d$ to contact or restart from
these pairs and the probability $r$ of restart satisfy
\[
 d=\one+Qd,\qquad r=b+Qr,\qquad
 J=\frac{c+wd}{1-wr}.
\]
We justify finiteness and the denominator by the following checks.

\paragraph{Integer enclosure.}
Put $B=2^{58}$. Starting at zero, update integer columns $D,R$
by taking the floors of $B\one+QD$ and $Bb+QR$. The updates
use the newest available entries. A complete unchanged sweep
verifies these floor identities simultaneously. The calculation
takes 73 sweeps. In particular $(I-Q)D\ge(B-1)\one$. Summing its
iterates bounds all partial sums of $Q^j\one$ by $D/(B-1)$.
Thus the expected duration is finite, and $(I-Q)^{-1}$ is the
nonnegative sum of the powers. The rounding errors give
\[
 \frac{D}{B}\le d\le\frac{D}{B-1},\qquad
 \frac{R}{B}\le r\le\frac{R}{B}+\frac{D}{B(B-1)}.
\]
Indeed each discarded fraction contributes at most $1/B$ per
live tick in the scaled equations. Rational substitution verifies
\[
 w\left(\frac RB+\frac D{B(B-1)}\right)<1,\qquad
 c+\frac{wD}{B-1}
 < U\left[1-w\left(\frac RB+\frac D{B(B-1)}\right)\right].
\]
This proves the claim. The same strategy costs at most $U$ at
every finite cap.
\end{proof}

\subsection{Equal costs on occupied prefixes}
For the rest of the lower proof let $\mu$ minimize the capped or
infinite mean. Its cost $A_H$ is at most $U$. All the following
tests use this one law against an independent copy. In particular
the distribution of the opponent is unconditional even when we
test a specified history of the first player.

\begin{lemma}[Occupied rows]\label{lem:occupied}
The conditional mean of $T\wedge H$ given any occupied private
prefix of one player equals $A_H$. For the vector $x$ of prefix
masses at length $h\le18$, let $r_i(j)$ be the four-placement
mean through $h$ with favorable completion. On $i=j$ replace
the parallel mean $h+1$ by $h+c_*$. Then
$r_i^\top x\le A_H$ whenever $x_i>0$.
\end{lemma}
\begin{proof}
Vary the weight on the given cylinder in the common law, preserving
the conditional laws on it and its complement. The cost is a
symmetric quadratic in the two weights. At an interior minimum
the two conditional rows agree, hence equal the mean. If the
mass is one this is immediate. At infinity all terms with positive
weights are finite. On a match of the private prefixes both parallel
orders are still live and have independent identically distributed
suffixes. At least 120 ticks remain, so Lemma~\ref{lem:finite}
and \eqref{eq:compass} apply. All other favorable completions
fit within $2h+1$ ticks.
\end{proof}

\subsection{The first exclusions}

Suppose a positive semidefinite $W$ satisfies $W[x]\le b$ at
the optimizer. For any real $y$ the test
\begin{equation}\label{eq:ball}
 \min_j\big\{r_i(j)-U+(Wy)_j\big\}>\sqrt{b\,W[y]}
\end{equation}
excludes $i$. Indeed the mean of the left-hand entries is at most
$x^\top Wy\le\sqrt{W[x]W[y]}$ if $i$ occurs. The sign of the
minimum is checked before squaring.

For $9\le h\le12$ independently reflect each canonical draw with
probability $1/2$. The resulting signed law in the directed game
has exactly the original four-placement mean. Apply the one-state
comparison at the first nine bits and expand every equal signed
prefix of lengths $0,\ldots,h-10$. By \eqref{eq:compass} and
\eqref{eq:stationary} the resulting sum of squares is at most
$A_H-c_*$. In detail, form a signed matrix $K$ by indexing
$QQ^\top$ on the first nine bits. For each such length $t$ add
$F_0F_0^\top$ on the next ten bits inside each matching prefix
of length $t$. The sum is empty for $h=9$. If $J$ sends a
canonical vector to its equally split signed copies, put
$W=J^\top KJ$ and $b=U-c_*$. Complement symmetry means the
entry for $i,j$ is $(K_{ij}+K_{i,\bar j})/2$. At these depths
every remaining directed continuation has at least 101 ticks.

For $h=13,14$ use the single root of Section~\ref{sec:tree}
with $a=h-9$. Its test $B-2\lambda\mathcal J\ge FF^\top$
gives \eqref{eq:ball} with $W=FF^\top$ and $b=2(U-\lambda)$.
Table~\ref{tab:domain} gives the exact domain counts. Each row
with a new length takes both children of every remaining word
unless stated otherwise.

\begin{table}[ht]
\centering\small
\caption{Domain checks for a minimizing law. The last two lines
use different factors at the same length.}\label{tab:domain}
\begin{tabular}{@{}rrrl@{}}
\toprule
Length & Offered & Remaining & Verification data\\
\midrule
9&256&40&\texttt{early.json}\\
10&80&61&\\
11&122&100&\\
12&200&165&\\
13&330&276&\texttt{stage13}\\
14&600&513&\texttt{stage14}\\
15&1026&750&\texttt{first15}\\
15&750&747&\texttt{last15}\\
\bottomrule
\end{tabular}
\end{table}
Before the fourteen-bit test we enlarge the domain. Project the
276 words onto their 150 twelve-bit prefixes and allow all four
two-bit extensions of each. Excluding a word in an earlier test
places no obligation to use that exclusion in every later test.

\subsection{Supporting planes and charges}

Each root comparison gives an inequality of the form
\begin{equation}\label{eq:support}
 A_H\ge\lambda+\tfrac12\|F^\top x\|^2+d^\top x .
\end{equation}
Here $d$ can be zero. For the last two rows of
Table~\ref{tab:domain}, use $d_i=\tfrac12\min_j E_{ij}$ on the
current domain, valid since $x$ has unit mass. For a vector $z$
define
\[
 t=(\lambda-U-\tfrac12\|z\|^2)\one+Fz+d.
\]
Completing the square gives $t^\top x\le A_H-U\le0$. The same
conclusion holds for convex combinations of these vectors. One
can include any retained node squares by lifting their rows to
the current word length and filling zeros outside the appropriate
prefix. For a nonnegative multiplier $\gamma$ the test
\begin{equation}\label{eq:exclude}
               t+\gamma(r_i-U\one)>0
\end{equation}
on every remaining coordinate excludes $i$ by
Lemma~\ref{lem:occupied}. This uses a second necessary inequality
for the same probability vector. It charges no extra cost to the
game. Each test is checked before its target is removed.

Two auxiliary trees, each with 558 nodes, have the 747 words as
root labels. Both start at $a=6$. Combine their root comparisons
separately with the final single-root test. For the first tree use
\eqref{eq:exclude} at length 15 and the lifted squares at 16 and
17. This leaves 1,586 words of length 17. For the second tree
intersect the surviving extensions at 16 and 17 with the prefixes
of this list. The tests at 15, 17 and 18 leave 2,874 words at
18 with 463 prefixes at 15. Each test at length $h$ uses only
squares determined by the first $h$ moves. All the unexpanded
nodes of either tree begin by tick 19, leaving 119 ticks.

We use more of the second tree's remainder $E$. Fix a subset $S$
of the 463 labels and put $f_i(j)=E_{ij}\1_{\{j\notin S\}}$
for $i\in S$. By symmetry,
\[
 \tfrac12 E[x]\ge\sum_{i\in S}x_i f_i^\top x.
\]
If $t+\gamma(f_i-b\one)>0$ with $\gamma>0$, then
$f_i^\top x>b$. This proves the charge $d_i=b$ in
\eqref{eq:support} for this tree. Start with zero charges, update
by maxima, and use only the preceding charges in each round.
The two cross blocks together pay each such term once. Restrict
the same subset $S$ when labels are removed. One round and
exclusions, followed by three more rounds and exclusions, leave
446 fifteen-bit words and 2,774 of the eighteen-bit words.

\begin{proof}[Proof of Theorem~\ref{thm:heads}]
The 446 words have exactly the seventeen stated eight-bit
prefixes. For each prefix take a separate tangent of the charged
second comparison. On all words outside that prefix the verified
entries of $t$ are strictly positive. A law omitting the prefix
would have $t^\top x>0$, a contradiction. This proves necessity
as well as sufficiency of the list as a description of the
support.
\end{proof}

\section{Changing one conditional law}\label{sec:change}

Six further exclusions exploit a feature of the cost matrix.
Changing the continuation on one eight-bit prefix affects the
remainder of the game through only three linear statistics.
We can therefore compare feasible replacements without solving
for the entire opposing law.

\begin{proposition}\label{prop:six}
At an optimum the history $010110110$, if occupied, must be
followed by $11$.
\end{proposition}
\begin{proof}
Let $A$ denote the prefix $01011011$ (91), of probability $m$,
and $B$ its complement. Theorem~\ref{thm:heads} gives $0<m<1$.
Of the 2,774 words retained in Section~\ref{sec:support}, 258
belong to $A$. Each of these starts, after the eight bits, with
one of the strings in the following table. Assign statistic
$g_i$ to the corresponding word $i$.
\[
\begin{array}{c|rrrrrr}
 \text{String}&11&101&1001&10001&011&0101\\
 \hline
 g_{i1}&0&0&0&0&1&1\\
 g_{i2}&0&0&0&0&0&1\\
 g_{i3}&0&1&2&3&0&0
\end{array}
\]
Let $\pi$ be the conditional distribution on the 258 labels and
$g=\sum_i\pi_i g_i$. For an opposing word in $B$ with first ten
bits coding $k$, define
\[
 \phi(k)=\big(\1_{\{428,372,376,374\}}(k)+2\1_{\{373\}}(k),
                  \1_{\{373,374\}}(k),\1_{\{374\}}(k)\big).
\]
For each eligible thirteen-bit opposing prefix $j$, the sum of
the four contact times against $i$ equals
\[
                        c_j+g_i\cdot\phi(k).
\]
This finite identity is checked by listing every extension of
the six short strings through thirteen bits. All four contacts
occur by then. In particular, the identity holds for arbitrary
continuations on those six cylinders, even for a proposed
replacement outside the 258 labels.

\paragraph{Bounding the external costs.}
Let $x$ denote the unconditional fifteen-bit distribution and
write $m\eta=\sum_{j\in B} x_j\phi(k_j)$. We use
\begin{equation}\label{eq:box}
 1.430<\eta_1<1.760,\qquad \eta_2>0.135,\qquad 0\le\eta_3<0.040.
\end{equation}
For each strict inequality, multiply by $m$ and write it as
$f^\top x>0$. Four tests on the 446 eligible prefixes verify
$t+\gamma f>0$ with $\gamma>0$ and $t$ a tangent from the
charged comparison in Section~\ref{sec:support}. Integration
proves \eqref{eq:box}. The weak inequality holds by definition.

\paragraph{Two necessary inequalities.}
Let $a$ be the four-placement mean for two independent copies
conditional on $A$. Fix $m$ and the conditional law on $B$.
The varying part of the original mean, divided by $m^2$, is
$a+\eta\cdot g/2$. Indeed the two cross rectangles have total
weight $2m(1-m)$ and the four placements have equal weights.
For a feasible replacement with self mean at most $a_0$ and
statistics $u$, set $f_j=\eta\cdot(g_j-u)/2$ and
$\bar f=\sum_j\pi_j f_j$. Optimality gives
\begin{equation}\label{eq:replace}
                   a-a_0+\bar f\le0.
\end{equation}
For occupied $i$, vary its conditional mass within $A$ as in
Lemma~\ref{lem:occupied}. Differentiating gives the actual response
against $A$ plus $\eta\cdot g_i/4$ equal to $a+\eta\cdot g/4$.
Lower-bound this response by the row $R_i$ on the 258 words at
length 18, including the directed diagonal of
Lemma~\ref{lem:occupied}. Together with \eqref{eq:replace} this gives
\[
                 R_i^\top\pi-a_0+(f_i+\bar f)/2\le0.
\]

\paragraph{Feasible replacements.}
Use the strategy of Section~\ref{sec:upper} conditional on $A$.
Set the probability $p$ of $+$ on move nine to $0.265$ if
$\eta_1\in[1.430,1.570]$ and to $0.250$ if
$\eta_1\in[1.570,1.760]$. Either works on the common boundary.
Keep both continuation rules and the original restart rule.
Forward multiplication through move thirteen verifies membership
in the six cylinders and gives $u_2=0$ for both choices.

On $A$ the opposed contacts are at one and five. The two parallel
orders survive eight. For ninth bits $i,j$ let $d_{ij}$ bound
the additional parallel mean from that point, counting move nine.
Use one plus the remaining mean at half-gap one for equal moves.
For different moves one order meets on move nine and the other
continues at half-gap two. Use one plus half that remaining
mean. All three remaining means are bounded using the corresponding
entries of $D/(B'-1)+(R/B'+D/(B'(B'-1)))U$ in the traversal
of Section~\ref{sec:upper}, where $B'=2^{58}$. Hence we can take
\[
 a_0=\frac{11}{2}+
 \frac{p^2d_{00}+(1-p)^2d_{11}+2p(1-p)d_{01}}{2}.
\]

\paragraph{Checking the corners.}
For the law conditional on $A$ alone use a separate instance
of Lemma~\ref{lem:tree}. It has 139 root labels at length 17
and 31 nodes. Retaining the root and the split at 91 gives
$a\ge\lambda_*+\|J^\top\pi\|^2/2$, where $J$ concatenates the two
factors after duplicating the root rows across the last bit.

The only labels with $g_{i2}=1$ are $93562,\ldots,93567$.
If one occurs, add \eqref{eq:replace} to $11/500$ times the
second necessary inequality. Replacing $a$ by the quadratic lower
bound gives an expression affine in $\eta$ at fixed $\pi$ and
replacement. Its coefficient of $\eta_2$ is nonnegative since
$u_2=0$. Take $\eta_2=0.135$ and use the four corners in
$(\eta_1,\eta_3)$ of each of the two rectangles. For each label
and corner a separate $z$ verifies, for every $j$,
\[
 \lambda_*+(Jz)_j-\tfrac12\|z\|^2-a_0+f_j+
 \tfrac{11}{500}\left(R_i(j)-a_0+\tfrac{f_i+f_j}{2}\right)
 >0.00011176 .
\]
There are $6\cdot2\cdot4=48$ tests. Averaging against $\pi$ and
restoring the quadratic proves strict positivity at every corner.
It is the same quadratic on the whole rectangle, so affine
interpolation gives a contradiction throughout. These six words
are all remaining descendants of the eleven-bit code 730.
Removing the last column of the table proves the proposition.
\end{proof}

\section{Continuation prices at the boundary of the tree}\label{sec:finish}

By Proposition~\ref{prop:six}, 2,768 of the 2,774 eighteen-bit
labels remain possible. Project them onto their 1,465 distinct
seventeen-bit parents. For this comparison allow both
eighteenth moves at each parent, thereby including 162 additional
labels. No restriction is imposed on subsequent moves.

Use the tree of Lemma~\ref{lem:tree} with $a=8$.
Both opposed contacts occur by seven on this domain. The tree
has 529 nodes including its root. At its boundary there are
449 matching blocks, all reached by tick 19. We use the following
additional comparison on each block.

\paragraph{Twelve further levels.}
Put $S_{0,s}=-2^{-25}\mathcal J$ for every state. By
Lemma~\ref{lem:finite}, the price $G_s+S_{0,s}$ holds at the
end of twelve further steps since $138-19-12=107$.
For each $k=1,\ldots,12$ and each $s=0,\ldots,7$ the supplied
matrices satisfy, entrywise,
\[
 M_s+D_s(S_{k-1})-P^\top S_{k,s}P-F_{k,s}F_{k,s}^\top
 \ \ge\ \frac{593679462507902}{2^{78}}\mathcal J.
\]
Induction on $k$ gives the continuation price $G_s+S_{k,s}$
whenever at least $107+k$ ticks remain. In a child square
the price is applied to the conditional law and multiplied by
the square of its mass. When the two signs differ the favorable
completion needs at most 21 ticks. Thus $S_{12,s}$ is inserted
once on each of the 449 boundary blocks in the appropriate
frame. These blocks cover 185,672 coordinates and are disjoint
from the blocks of expanded children at their respective nodes.

\paragraph{Prices at internal prefixes.}
A later comparison may stop \emph{before} this boundary.
For a nonroot expanded prefix $v$, write
$\Pi_v=G_s+T_v$ on the incoming nine-bit labels, expressing
both matrices in the frame of $v$. Use $I_v$ from
Lemma~\ref{lem:tree}, including the boundary insertions just
described. The same entrywise check as in \eqref{eq:tree}
gives at every such $v$
\begin{equation}\label{eq:localprice}
 M_v+I_v-P_v^\top T_vP_v-F_vF_v^\top
 \ \ge\ \rho\mathcal J,\qquad
 \rho=\frac{559348118661929}{2^{78}} .
\end{equation}
The check covers 319,816,221 ordered entries across the tree
including the root. Only the nonroot inequalities are needed here.

Indeed, condition both players on $v$ and test
\eqref{eq:localprice} on their common ten-bit probability vector.
The subtraction in $M_v$ removes the lifted $G_s$ and the
displayed subtraction removes the lifted $T_v$. Thus one step
with the indicated child prices pays $\Pi_v$ and at least $\rho$
more. If a matched child $vb$ has additional guaranteed cost
$e_{vb}$ above its price, it contributes a further $p_b^2e_{vb}$,
where $p_b$ is the conditional probability of sign $b$. Omit
zero-mass children. Backward induction from the boundary proves
validity of every $\Pi_v$ on the stated domain.

The equality of the eight-step supports is a finite structural
conclusion. Once the sixth column in Section~\ref{sec:change} is
removed, the effect of the conditional law on $A$ against the rest
of the support depends on just $g_1$ and $g_3$. Its self cost
still depends on the full continuation. Neither this reduction nor
the existence of a finite strategy with mean at most $U$
establishes a finite-state optimum. The exact value and the
stabilization of individual optimal probabilities as the horizon
grows remain open.

\section{The lower bound at an ordinary optimum}\label{sec:sharpening}

Fix a minimizing law. Existence and the reduction to walks are
essential here. Section~\ref{sec:finish} gives 1,465 possible
words at length 17. Denote their unconditional masses by $x$.
All refinements below refer to intended walks continued past
possible contact. Two players' masses multiply. Successive signs
of one player need not be independent.

For the lower bound we may suppose throughout this section that
\[
 V\le\Lambda:=4.250668 .
\]
Otherwise the conclusion already holds. The number $\Lambda$
is a threshold for this case split.

\subsection{Two tests for the same distribution}
If a prefix $i$ has positive mass, let $\nu_i$ be the conditional
law there. The law $(1-s)\mu+s\nu_i$ is feasible for both signs
of sufficiently small $s$. Its cost against itself has derivative
zero at zero. Indeed the restrictions of the nonnegative cost
kernel to this cylinder are integrable since $\E T<\infty$.
Symmetry gives
\begin{equation}\label{eq:rowv}
 \E_{\nu_i\otimes\mu} T=V.
\end{equation}
This condition applies to the whole rival distribution regardless
of which other cylinders have changed.

For a prefix $i$ of length $d\le17$ let $c_i$ be its row on the
length-17 labels. Average the four first contacts, charging
$d$ plus the remaining half-distance for each miss. On the
identical prefix the two parallel placements leave independent
copies of the same conditional law in a common direction at
distance two, with fair order. Replace the one tick allowed for
each by $17/4$, valid by Lemma~\ref{lem:finite} and monotonicity.
This adds $13/8$ to the row on that block. By \eqref{eq:rowv},
\[
 x(i)>0\quad\Longrightarrow\quad c_i^\top x\le V\le\Lambda.
\]
Here and below, an inequality for a conditional law is used
only on its positive-mass branch.

The other test uses the cancellation in Lemma~\ref{lem:tree}.
Write $J_{\rm tr}$ for the ordinary cost of the comparison on the
1,786-node plan, before improving its terminal prices. To compute
$2J_{\rm tr}$, use the root of Section~\ref{sec:tree} with
$a=8$. Count each opposed contact once with weight $1/2$.
If the first eight signs differ, charge each parallel order
with weight $1/2$ through tick 17 with favorable completion.
If they agree on $v$, charge eight ticks plus $\Pi_v$ for
the two parallel orders together.

An expansion from depth $d$ to $h>d$ uses all permitted
extensions through $h+9$. Lift and subtract the incoming
continuation price once. For prefixes that separate by $h$,
charge each parallel order with weight $1/2$ up to its first
contact through $h+9$, using favorable completion on a miss
and deducting the $d$ ticks already counted. For each common
prefix $v$ of length $h$, charge $h-d$ and its new continuation
price. Within the original tree this is $\Pi_v$. At distance
$j$ below a boundary prefix, including $j=0$, it is
$G_s+S_{12-j,s}$ in the current frame. The plan has $j\le12$.
Conditioning on each matching prefix proves $J_{\rm tr}\le V$ for the
optimal law. An expansion replaces a price, so only prices at
the final stops remain.

The following transfers certify this new comparison and are
distinct from the fixed $T_v$ used to define $\Pi_v$.
At a node with integer factor
$A$ divide $A$ by $2^{42}$. Subtract $\lceil AA^\top/2^{40}\rceil$
in units of $2^{-44}$ from its table including the children's
messages. The message to the preceding node takes the minimum
for each pair of incoming labels over all their extensions.
Thus the residual after lifting the outgoing message is
entrywise nonnegative. The least entry at the root is
$149557064544829$ in doubled time. Put
\[
 L_t=\frac{149557064544829}{2^{45}},\quad
 C=\frac{24503429829724329699}{5764607523034234880},\quad
 D_0=\frac{101}{10^8}.
\]
Let $F_0$ be the scaled root factor, $G=F_0F_0^\top$ and $R$
the residual after subtraction of the root minimum. For each
eight-step group $g$, let $y_g$ refine $x_g$ through time 21
if $g=91$ and 22 otherwise. Write $F_g,E_g$ for the corresponding
factor and residual. In actual units the two tests give
\begin{equation}\label{eq:tree2}
 2(J_{\rm tr}-L_t)\ge x^\top(G+R)x+
 \sum_g\left(\|F_g^\top y_g\|^2+y_g^\top E_g y_g\right),
 \qquad J_{\rm tr}\le V\le\Lambda<L_t+D_0 .
\end{equation}
The last inequality follows by substituting $L_t$ and $D_0$.
The $R,E_g$ in this expression have already paid all outgoing
messages. Additional squares and rounding remainders can be
retained in the same sum.

\subsection{Screening the support}
We give the numerical reductions and the tests used to check
them, since using the support of the feasible strategy here
would invalidate the lower bound. In the preliminary comparisons
a positive prefix imposes \eqref{eq:rowv}. The cost of a
replacement starting at that prefix is bounded by pricing the
changed row and its internal square separately, as in
Section~\ref{sec:change}. A lower estimate for a live order
counts the additional time until the rival makes the requisite
number of closing signs, even if the focal player moves towards
the rival at every step. The two conditional tables for an
eight-step opening can be combined with any convex weights
chosen separately for that opening. For a linear row term one
augments the mass vector by a last coordinate equal to one
before applying the Gram comparison.

The preliminary tables use reference levels at least $\Lambda$.
In a straight pursuit that has met every outside rival by time
$t$, only two parallel copies of the same walk can still be
apart. They are at distance two. Each player can independently
start afresh at $t$ with the minimizing law and a new fair
orientation. The additional mean on either surviving order is
$V\le\Lambda$. This justifies the self-cost estimates for
prefixes 187 and 217 without assuming any particular minimizing
law. The last three tests below use a specified restart law
because one of them also needs a bound on a first passage.

\begin{table}[ht]
\small\centering
\caption{Successive exclusions at time 17. Intervals of integer
labels include both ends. The program names refer to the
opening checks of \citet{VerificationV5}.}\label{tab:screen5}
\begin{tabular}{@{}llr@{}}
\toprule
Comparison & Labels deleted & Remaining\\
\midrule
First prefix tests & $47880$--$47882$, $52799$, $52831$, & \\
 & $52960$--$52963$, $55560$--$55563$ & 1,452\\
\texttt{exclude217} & $55552$--$55559$ & 1,444\\
\texttt{last\_rival} & $47744$ & 1,443\\
\texttt{first\_turn} & $47878,47879$ & 1,441\\
\texttt{paired\_trials} & $47877$ & 1,440\\
\bottomrule
\end{tabular}
\end{table}

For instance, when testing prefix 217 at nine moves,
continuing with eight pluses attains the earliest remaining
outside contacts on the tested domain. Its two parallel
self comparisons still require the common-direction estimate.
The first line of Table~\ref{tab:screen5} tests prefixes
5985 and 6945 at length 14, 824 at length 11, and 1650 and
1655 at length 12. Complementary cases used to exclude 217
are checked before intersecting the support lists. The
remaining tests compare a rival's delayed contact, a turn
after prefix 187 and the cost of the remaining branch,
respectively. Each deletion requires a strict contradiction
to the cost of an occupied response or a strict saving by a
feasible replacement.

\paragraph{How the last three deletions work.}
Set $\widehat U=4.250668907572776568$, the reference level in the tables.
In the case under consideration $V\le\Lambda<\widehat U<U$.
If $s$ is a
nonnegative function of one's eight-sign opening, with mean
$\bar s$, conditioning on each player's opening gives
\[
 \E[(s_i+s_j)(T-\widehat U)/2]=\bar s(V-\widehat U).
\]
Write $C_s$ for a tree minorant of the left side, $g$ for a
lower price for an occupied response, and $P$ for the affine
upper estimate on $V$ proved below. The tables evaluate the
restart term at $\widehat U$ instead of $U$. Write
$\varepsilon=(U-\widehat U)/2$ and $P_0=P-p\varepsilon$,
where $p$ is the mass of prefix 187 at nine moves. The three
comparisons have the form
\[
 C_s+\eta\{g-\widehat U-\alpha(P_0-\widehat U)\}\ge n/2^{45}.
\]
In the order of the last three rows, the triples $(\eta,\alpha,n)$ are
\[
 (.000865,0,2638768),\qquad (.0018,.55,16888477),\qquad
 (.0025,.62,4116537).
\]
The first two use $s=1$. The last
uses the positive weights in \texttt{paired\_trials}, in
millionths. Since $P_0\ge V-\varepsilon$, in all three cases
\[
 g-V\ge n/(2^{45}\eta)+
        (\bar s/\eta+1-\alpha)(\widehat U-V)-\alpha\varepsilon>0.
\]
Indeed $2\varepsilon<\widehat U-\Lambda$ and $\alpha<2/3$.
The first comparison needs no restart estimate since $\alpha=0$.
For the middle test use the lower envelope of the two rows
outside their common 16-prefix and the common-direction
estimate inside it. For the two individual rows retain
additional closing times on the indicated live orders.

For completeness we justify the upper estimates in these
tests. Let $B_0$ be the cost of word 47872 against the unnormalized outside
law. After deletion of 47744 this straight pursuit meets all
outside words by time 17 and is fastest against each. Put
$H_t=(6+2t+2U)/4$. Only the term $pH_t$ in either estimate
depends on the restart cost, which explains the correction
$p\varepsilon$. A fresh restart uses Section~\ref{sec:upper}.
Before reflection the first three signs are $001,010,011$.
By Table~\ref{tab:open} only words 30 and 31 begin with $001$,
of total mass $1040968763339352/2^{52}<.2332$. After fair
reflection either prescribed sign therefore appears by time
three, with mean first date at most $1+(1+.2332)/2=1.6166$.

If $p>0$, let $B'$ and $H'$ be the actual outside and
self costs of the conditional law. Then $V=B'+pH'$.
Change that branch at fixed mass, with new costs $B_c,H_c$,
and allow changes elsewhere that increase the outside square
by at most $A$. Optimality gives
\[
 V\le B_0+pH_c+2(B_c-B_0)+A/p-(B'-B_0).
\]
Indeed the change is at most
$2p(B_c-B')+p^2(H_c-H')+A$. Straight pursuit through 17
and a fresh restart give $P=B_0+pH_{17}$ for the middle
test. When $p=0$, $B_0\ge V$ follows by adding a small mass
of this finite-cost response.

For the last test write $m_i$ for a 17-word mass and put
\[
 u=m_{47745},\quad v=m_{47746},\quad
 w=m_{47683}+u+v+m_{47747},\quad
 y=\sum_{i=47874}^{47877}m_i,\qquad k=.3124.
\]
The four words in $w$ are precisely the live outside rivals
at 15. Each path counted in $y$ loses at least one further
tick against these rivals and a second against 47746. Hence
$4p(B'-B_0)\ge y(w+v)$. We claim
\[
 V\le P=B_0+pH_{16}-ky+1.33u+.22v .
\]
For $p>0$ set $r=y/p$ and $Q=2u^2+uv/2+v^2/2$. The
straight pursuit above and the following two replacements give
\begin{align*}
 V-B_0-pH_{16}+ky
 &\le r\{kp-(w+v)/4\}\\
 &\quad+\min\{p/2,\ .3083u+u^2/p,\\
 &\hspace{64pt}-kp+(w+v)/4+.65415u+Q/p\}.
\end{align*}
First pursue through 16, restart, and insert two minuses
after 47745 before resuming its original continuation.
Only the order against 47745 can be delayed, by the restart's
first plus time less one. The outside increase is at most
$u^2$. Next pursue through 15 and choose $011$ or $100$
independently with equal probabilities before restarting.
Insert four minuses after 47745 and one after 47746. For
different choices the two parallel contacts take one and
three ticks. Equal choices cost at most $3+U$ more, giving
$H_c\le H_{16}-(U-3)/4<H_{16}-k$. Choice $100$ loses one
tick on $w$ and another on $v$. Against 47745 the straight
contact is at tick 17. After $011$ the paths are level in
displacement at 18 and the opponent takes three further
minuses. Contact occurs at $18+L$, where $L\le3$ is the
first plus date of the restart. This costs at most $1+1.6166$
extra in mean on $u$. On the outside, insertions
can only help unchanged pursuers. Equal prefixes cost at
most their insertion lengths on the surviving orders. When
47746 pursues 47745 the delay is at most one tick. Indeed,
at elapsed time $j+1$ after tick 17 the new pursuer is one
unit behind its old position at $j$. The other path has
displacement $-\min(j+1,4)+X((j-3)_+)$ from its position at
17, at most $X(j)-1$ by the speed bound on its old continuation
$X$. Earlier contact can only help. The two parallel orders on each
self pair and the one live order on each cross pair therefore
give $A\le(4u^2+v^2)/2+uv/2=Q$.

Since $w+v\ge u+2v$, for $u+2v\ge4kp$ the term
multiplying $r$ is nonpositive. Use $p/2\le u$ if
$u\ge p/2$ and $.3083u+u^2/p\le .8083u$ otherwise.
For $u+2v<4kp$ the common term is at most $kp-u/4-v/2$.
A violation would therefore require both
$(k+1/2)p>1.58u+.72v$ and
$G(p)=kp^2-(1.2717u+.72v)p+u^2>0$.
In particular $p>1.9u$. Averaging the last two with weights
$1-r,r$ gives a bound $.65415u+Q/p$, which suffices if
$u=v=0$. Otherwise $p<Q/S$ with $S=.67585u+.22v$.
But $G(1.9u)\le0$ and all five coefficients of $S^2G(Q/S)$
are negative. Convexity gives a contradiction. The case
$p=0$ again follows from the straight response.

On these 1,440 indices keep all 1,465 columns of $F_0$.
Keep half of $R_{ij}$ if the eight-step labels lie on different
sides of the cut $g\le94$, and zero otherwise. Call the result
$R'$. The vector $h$ in the certificate has denominator $2^{40}$.
For $z=h^\top x$, form
\[
 K=\left\lfloor G+R'+2\mathcal J+hh^\top\right\rfloor_{40},
\]
where the floor is entrywise on the grid $2^{-40}\mathbb Z$.
The checker subtracts an integer Gram product from a positive
multiple of $K$ and verifies strict diagonal dominance with
positive diagonal of the remainder. Consequently $K$ is
positive definite and
\begin{equation}\label{eq:oneaxis}
 J_{\rm tr}\ge L_t+\tfrac12x^\top Kx-1-\tfrac12 z^2+
               \tfrac12\sum_g\|F_g^\top y_g\|^2 .
\end{equation}
On $|z-a|\le d$, use
\[
 \tfrac12x^\top Kx\ge v^\top Kx-\tfrac12v^\top Kv,\qquad
 -\tfrac12z^2\ge-az+(a^2-d^2)/2 .
\]
For a candidate occupied row add a nonnegative multiple of
$c_i^\top x-(L_t+D_0)$. If the least affine value on the
remaining simplex exceeds $L_t+D_0$, this row is impossible
on that interval. With zero multiplier the test can eliminate
an interval outright. The first two rounds delete 145 and
41 labels. The 11 overlapping intervals left after the global
tests have a union of 1,254 possible labels. The local tests
keep their own lists. The checker verifies interval coverage
and each deletion before using it.

\subsection{Recovering a strict constant from the residuals}
We next prove $J_{\rm tr}>C$. In this step we use the uncut residual,
before applying \eqref{eq:oneaxis}. The rounding surplus of
the root product in units of $2^{-44}$ is
$H=\lceil 2^{44}G\rceil-2^{44}G$. For every retained index $i$
the supplied vector $v_i$ satisfies
\[
 \min_j\{H_{ij}+(F_0v_i)_j\}
       -\sqrt{2D_0}\,\|v_i\|>7/20 .
\]
Check the sign before squaring. By \eqref{eq:tree2} and
Cauchy--Schwarz, $(Hx)_i>7/20$. This recovers
$7/(20\cdot2^{45})$ in ordinary time.

Here are the remaining rules of the finite calculation. Let
$W$ comprise the half squares of the root, the first refinements
and 110 subsequent binary refinements, together with
$x^\top Rx/2$ and $\sum_g y_g^\top E_g y_g/2$. Thus
\[
 J_{\rm tr}>L_t+7/(20\cdot2^{45})+W .
\]
Assume $W\le D_1=74939897799/2^{60}$. Keep componentwise
lower estimates on masses and on residuals times masses.
The following identities describe how these estimates are
certified and combined.
\begin{enumerate}
\item For a square use $\|F^\top y\|^2/2\ge
 (Fv)^\top y-\|v\|^2/2$. If a lower estimate for
 $W+\beta f$ exceeds $D_1+\beta m$, with $\beta>0$,
 then $f>m$. Here $f$ can be a mass or a row applied to
 the mass vector. With $\beta=0$ the comparison contradicts
 the assumed ceiling. A temporary assumption $f\le m$ is
 discharged by such a contradiction before its opposite
 is used outside the case.
\item For $0\le d\le x$ and $\ell\le Rx$ put $q=\max(Rd,\ell)$
 componentwise. Expanding $(x-d)^\top(Rx-q)\ge0$ gives
 \[
 x^\top Rx\ge (Rd+q)^\top x-d^\top q.
 \]
 For a child group let $P y=x_g$ be marginalization.
 Initialize $B_{aj}=\min_{b\mapsto j}(E_g)_{ab}$. For
 $a\mapsto i$ update all entries simultaneously six times by
 \[
 B'_{aj}=\left\lfloor
 \tfrac12\left(B_{aj}+\min_{b\mapsto j}
            (2(E_g)_{ab}-B_{bi})\right)\right\rfloor_{44}.
 \]
 The two inequalities before averaging give
 $B'_{aj}+B'_{bi}\le2(E_g)_{ab}$. Hence
 $Q=E_g-(BP+P^\top B^\top)/2$ is entrywise nonnegative and
 $y^\top E_g y/2=y^\top(BP+Q/2)y$.
\item Write $M=BP+Q/2$. If $y\ge e\ge0$ and $My\ge p$, expand
 $y^\top My=e^\top My+(y-e)^\top p+
 (y-e)^\top(My-p)$. Mass lower bounds on a family of
 descendants permit reserving that much mass in $y-e$ and
 using the minimum coefficient on that family. Subtract
 each reservation before using the remaining mass. For
 example, if $u$ remains and $u\ge l\ge0$, $My-p\ge r\ge0$,
 its unused product dominates
 $l^\top(My-p)+r^\top(u-l)$. The same argument applies to
 a family after subtracting the coordinatewise minimum row
 from its rows. The differences are nonnegative and may
 be priced using the existing mass floors.
\end{enumerate}
Minimize the resulting linear form over extensions before
passing it to the parent. At the root the minimum with
$x\ge d$ is the value at $d$ plus the remaining mass times
the least coefficient. The 77 stages use these rules with
40 temporary tests. In stages 58--76 the separate gains for
groups $63,108,112,114$ add because the corresponding costs
are disjoint. A test changing one group's directions omits
the largest gain, which covers the loss of any one group.
The final comparison has no open assumption and zero tilt.
It contradicts $W\le D_1$. Since
$L_t+7/(20\cdot2^{45})+D_1=C$, the strict estimate follows.

\subsection{Uncharged terminal costs}
It remains to bound the difference between the true cost and
$J_{\rm tr}$. Set
\[
 (\gamma,\tau,\rho)=
 2^{-78}(595600990010752,593679462507902,559348118661929).
\]
The base and recursive tables in Sections~\ref{sec:directed-input}
and~\ref{sec:finish} have respective margins $\gamma$ and $\tau$.
Let $r$ be the infimum over base states and conditional laws of
the true directed cost minus the base price. It is finite from
below because the tables are finite. A split with probabilities
$p,1-p$ gives at least $\gamma+(p^2+(1-p)^2)r$ above that price.
If $r\le0$ this would give $r\ge\gamma+r$. Thus $r>0$ and then
$r\ge2\gamma$. The improvement over the finite boundary price is
\[
 a_0=2^{-25}+2\gamma,\qquad a_k=\tau+a_{k-1}/2.
\]
In fact $a_{12}-2\rho=72563352773989377/2^{88}>0$.
Above the boundary, \eqref{eq:localprice} propagates the excess
$2\rho$ since $\rho+2\rho(p^2+(1-p)^2)\ge2\rho$.
On the final 1,254-label domain the 1,876 stops partition
the allowed paths. Six stop inside the original tree, with
indices $10187,23016,40688,46023,47296,162738$ when the
binary prefix is preceded by a leading one. Use $2\rho$ there
and $a_{12-j}$ at the other stops. Each excess is multiplied
by the squared prefix mass in doubled time. No excess at an
ancestor is added separately.

Pool the disjoint terminal events by their ancestor through at
most 17 signs. If the positive coefficients of the terminal
squares in one group are $a_j$, the sum of their squared-mass
charges in doubled time is at least $cm^2$, where $m$ is total
mass and $c=(\sum_j1/a_j)^{-1}$. Round $c$ down to the grid
$2^{-90}\mathbb Z$. There are 868 such groups.

For three groups, indexed with the sentinel by 10187, 23016
and 40688, use additional splits in a 3,000-node refinement
to replace the scalar estimate. On unit conditional masses
$y$ at the refined leaves, the doubled improvement dominates
$y^\top(H+E)y$, with $H$ the sum of lifted Gram products and
leaf charges and $E$ the entrywise nonnegative differences left
over. For a proposed vector $v$ test the contrary inequality
$y^\top(H+E)y\le v^\top y$. Maintain $p\le Ey$, initially zero.
A square tangent $t=2Hq-(q^\top Hq)\one$ gives
$(t+p-v)^\top y\le0$. For any block $I$ and $k\ge0$ one can
raise $p_i$, $i\in I$, to at least
\[
 \min_j\{\min_{l\in I} E_{lj}+k(t_j+p_j-v_j)\}.
\]
The final test has $\min_j(t_j+p_j-v_j)>0$. The integer
implementation rounds the lower estimates down and allows for
the error in the Gram entries before each test. Constant $v$
gives the improved scalar. For the first two groups one also
uses $v$ depending on the length-17 ancestor, with 341 tests
in total.

Let $s$ be the conditional mean of these latter coefficients
and $b$ their maximum. In ordinary time the improvement is
at least $m^2\max(c,s)/2$. For $M,u\ge0$ with
$(Mc+u(b-c))^2\le M^2cb$ when $b>c$, a lower plane is
\begin{equation}\label{eq:tailplane}
 m\{Mc+u(s-c)\}-cM^2/2 .
\end{equation}
For $s\le c$ use the scalar tangent. On $[c,b]$ the affine
coefficient is bounded by $M\sqrt{cs}$ by concavity and the
two endpoint checks. Complete the square. At zero mass take
$ms=0$. For every other group take $u=0$.

\subsection{Combining the estimates}
\begin{proof}[Proof of Theorem~\ref{thm:sharp}]
Take a weight $0<\lambda<1$ on \eqref{eq:oneaxis} and the
remaining weight on $J_{\rm tr}>C$. Add \eqref{eq:tailplane} once per
terminal group to the resulting strict estimate. On each of
the 11 intervals apply the two affine estimates for $K$ and
$z$ above. For group $g$, directions $v_k$ and weights $b_k\ge0$,
put $(r_k)_i=\min_{j\mapsto i}(F_gv_k)_j$. Then
\[
 \tfrac12\|F_g^\top y_g\|^2\ge
 \sum_k b_k r_k^\top x_g-
       \tfrac12\Big\|\sum_k b_k v_k\Big\|^2 .
\]
This is the tangent at the sum of the weighted directions,
followed by marginalization. The norm includes the cross terms.
The certificate uses 180 directions over the groups.

Two optional branch tests use prefix 29248 at time 16 and
11968 at time 15. Either the prefix is absent, in which case
all its descendants have zero mass, or the conditional minus
probability $q$ lies in $[0,1/4]$ or $[1/4,1]$. Impose the
corresponding linear mass inequality and the price tests for
the parent and the child known to have positive mass. For
rivals outside the parent, revealing one more step gives
nonnegative improvements $D_+,D_-$ to its earliest completion
row. Extend both by zero on the parent block. Independence
and \eqref{eq:rowv} give
\[
  \{c_i+(1-q)D_++qD_-\}^\top x\le V.
\]
Retain $3D_+/4$ on the first interval or $D_-/4$ on the second.
The unchanged parent block uses the unconditional comparison
given that both draws reached the parent.

Add nonnegative multiples of the resulting nonpositive tests,
using $\Lambda$ rounded upwards at $2^{-62}$ in place of $V$.
The least coefficient on the allowed simplex, including all
constant terms, is a strict lower bound. The 46 supplied
planes cover all nine combinations on each interval. The
checker tests the endpoints and every intervening open cell,
allowing a plane that omits a branch test to cover all its
outcomes. No other probability is held fixed.

The least increment over $C$ occurs at plane 11, numbering
from zero. Rounding that increment down at $10^{-19}$ gives
\[
 V>L_*:=C+\frac{5527218578}{10^{19}}
 =\frac{93473166782037942041852335341931}
        {21990232555520000000000000000000}.
\]
Since $L_*<\Lambda$, the same conclusion holds in the omitted
case $V>\Lambda$. Proposition~\ref{prop:response} gives $V<U_*$.
In particular $U_*-L_*<0.000000939106015840502272$.
\end{proof}

The calculation constrains all optimal laws simultaneously.
It leaves open whether all optimizers assign the same probability
to the ninth-step history $010111011$.

\section{Directed and undirected rendezvous on the line}\label{sec:finite-compass}

At cap six a directed grid law can improve on the ordinary optimum
with an arbitrarily small first-move bias, but cannot do so with a
fair first move. At cap nine a small bias hurts,
although a larger one helps. At cap $11.95$ a common orientation helps
even when the first move is fair.

For a real cap $h>0$ retain the objective $\E(T\wedge h)$ and write
$A_h$ for its ordinary minimum. On the directed line the players
share a positive direction. Their initial order is still fair and
unknown, and they independently sample the same law. Let $D_h$ denote
the directed minimum. Lemma~\ref{lem:grid} applies to either model
since the transformation works for each pair of paths and signs.
Only $n=\lceil h\rceil-1$ moves matter. For signed words $u,v$ put
\[
 K_h(u,v)=\frac12\sum_{\sigma=\pm1}
 \min\bigl(\{h\}\cup
 \{j\in\{1,\ldots,n\}:X_u(j)-X_v(j)=2\sigma\}\bigr).
\]
Write $G[z]=z^\top Gz$ for a symmetric matrix $G$. The minimum of
$K_h[p]$ over word laws $p$ is $D_h$. Independent fair orientations
give precisely the reflection-invariant laws, with minimum $A_h$.
For $h>1$ let $F_h(m)$ be the directed grid minimum at prescribed
mean first sign $m=\Pr(+)-\Pr(-)$. Thus the fair-start minimum
$B_h=F_h(0)$ satisfies $D_h\le B_h\le A_h$.

\subsection{What a common direction changes}

A player without a compass may choose any law for the walk
relative to the first step. A player with a compass can also
condition that law on the absolute direction of the step. The
following decomposition separates this freedom from the choice
of a bias.

Let $p,q$ be laws on positive-first words and let $\bar q$ be
the reflection of $q$. On positive-first words write
$P_h(u,v)=K_h(u,v)$ and $O_h(u,v)=K_h(u,-v)$. Both matrices
are symmetric, by exchange of the players and simultaneous
reflection. A directed player starts positively with probability
$r$ and uses $p$ in that case, or $\bar q$ on a negative start.
Conditioning the two independent draws on their first signs gives
\[
 K_h[rp+(1-r)\bar q]
 =r^2P_h[p]+(1-r)^2P_h[q]+2r(1-r)p^\top O_h q.
\]
This parametrizes all directed laws, including $r=0,1$.
For the undirected game the two conditional laws in relative
coordinates coincide and $r=1/2$. Its cost is
$a_h(p)=(P_h[p]+O_h[p])/2$.

With a single relative law $p=q$, bias $m=2r-1$ changes the cost
by $m^2(P_h[p]-O_h[p])/2$. With a fair start, allowing two relative
laws instead gives
\begin{equation}\label{eq:compass-pair}
 K_h[(p+\bar q)/2]=\frac{a_h(p)+a_h(q)}2-\frac14 O_h[p-q].
\end{equation}
Consequently $B_h<A_h$ if and only if some pair satisfies
\[
 O_h[p-q]>2\bigl((a_h(p)-A_h)+(a_h(q)-A_h)\bigr).
\]
At a tie between ordinary minimizers the right side vanishes.
Section~\ref{sec:fair-clock} shows that a strict saving obtained
this way persists beyond the tie.

\paragraph{Passage to the infinite game.}
Let $B_\infty$ be the fair-start directed infimum on grid walks.
For the directed value $R_c$ of Section~\ref{sec:model} we have
\[
 D_n\uparrow R_c,\qquad B_n\uparrow B_\infty,\qquad
 A_n\uparrow V,\qquad R_c\le B_\infty\le V .
\]
Indeed, extend minimizing word laws arbitrarily to infinite walks,
preserving reflection symmetry in the undirected case. Take a
subsequence along which every prefix mass converges. The limiting
law retains the relevant first-sign or symmetry constraint. At
each fixed integer cap its cost is continuous in finitely many
masses, so it is at most the limit of the minima at the increasing
caps. Monotone convergence gives the same bound on its full mean.
The reverse inequality follows by truncation. Thus $R_c<V$ holds
exactly when $A_n-D_n$ stays bounded away from zero along some
unbounded sequence of integer caps. The finite comparisons below
leave this criterion open.

\subsection{An exact solution at cap six}\label{sec:compass-six}

\begin{theorem}\label{thm:compass-six}
At cap six,
\[
 F_6(m)=\frac{159}{44}-\frac{m^2}{5}\quad (|m|\le 1/22),
 \qquad
 D_6=\frac{26331}{7288}<B_6=A_6=\frac{159}{44}.
\]
The optimal directed five-move law is unique up to reflection and
has $|m|=259/3644$. The saving is $57/80168$.
\end{theorem}

\begin{proof}
\emph{Nine groups of words.}
Number the canonical five-move words $0,\ldots,15$ in binary,
with $+=0$ and $-=1$, retaining the leading zero. Group them in
the following order, keeping the reflected words separately,
\[
 \{7\},\ \{11\},\ \{12\},\ \{13\},\ \{14,15\},\
 \{0,\ldots,5\},\ \{6\},\ \{8,9\},\ \{10\}.
\]
Let $p_i,q_i$ be the unconditional masses of group $i$ and its reflection.
Put $x=p+q$ and $y=p-q$. Then
$\one^\top x=1$, $\one^\top y=m$ and $|y_i|\le x_i$.
Conversely, $p=(x+y)/2$ and $q=(x-y)/2$ recover the masses.

For canonical words $u,v$ write $P^0_{uv}=2K_6(u,v)$ and
$O^0_{uv}=2K_6(u,-v)$. Let $b_u(k)$ count minus signs through move
$k$. The two terms of $P^0_{uv}$ are the first times
$b_u(k)-b_v(k)$ reaches $1$ and $-1$. For $O^0_{uv}$ one time is
$1$ and the other is the first $k$ with $b_u(k)+b_v(k)=k+1$.
Use $6$ for a missing time. For example, $7={+}{+}{-}{-}{-}$
and $11={+}{-}{+}{-}{-}$ give $P^0_{7,11}=2+6$ and
$O^0_{7,11}=1+5$.

Take the minimum in each block of $P^0,O^0$ to obtain $P,O$,
with three diagonal refinements for $P$. In each two-word group
the diagonal costs are $12$ and the cross cost is $11$, so equal
splitting gives the minimum coefficient $23/2$. In group six use
$9$. Only the pair $\{3,4\}$ falls below $9$, with cost $8$.
For masses $s,t$ on that pair the diagonal surplus
$3(s^2+t^2)$ covers the deficit $2st$. The resulting tables are
\begingroup\small\setlength{\arraycolsep}{2.5pt}
\[
 2P=\begin{pmatrix}
24&16&14&16&16&18&22&12&14\\
16&24&16&18&18&16&16&20&22\\
14&16&24&22&20&16&16&18&18\\
16&18&22&24&20&16&16&18&18\\
16&18&20&20&23&16&16&18&18\\
18&16&16&16&16&18&18&14&16\\
22&16&16&16&16&18&24&12&16\\
12&20&18&18&18&14&12&23&20\\
14&22&18&18&18&16&16&20&24
 \end{pmatrix}
 \qquad
 O=\begin{pmatrix}
6&6&7&6&5&7&7&7&7\\
6&6&7&6&5&7&7&7&7\\
7&7&4&4&4&7&7&7&7\\
6&6&4&4&4&7&7&7&7\\
5&5&4&4&4&6&5&6&5\\
7&7&7&7&6&7&7&7&7\\
7&7&7&7&5&7&7&7&7\\
7&7&7&7&6&7&7&7&7\\
7&7&7&7&5&7&7&7&7
 \end{pmatrix}.
\]
\endgroup
For a law of cost $c$ this gives
\begin{equation}\label{eq:six-groups}
 4c\ \ge\ M[x]+N[y],\qquad M=P+O,\quad N=P-O.
\end{equation}
Indeed, the right side equals $2P[p]+2P[q]+4p^\top Oq$.
On the first five groups every block used here is constant except
the same-sign block on $\{14,15\}$. Consequently equality holds
for laws supported there that split this pair equally within each
sign. Such laws realize every feasible $(x,y)$ supported on these
five groups.

\emph{A sum of squares proves the strict saving.}
First suppose the law is reflection invariant, so $y=0$.
Number the groups from $1$ to $9$. Componentwise, the rows of $M$
satisfy
\[
 M_{7,\cdot}\ge M_{1,\cdot},\qquad
 M_{9,\cdot}\ge M_{2,\cdot},\qquad
 5M_{6,\cdot}\ge 3M_{1,\cdot}+2M_{5,\cdot}.
\]
Move mass from group seven to one, from nine to two, and from six
to one and five in the ratio $3:2$. Applying these row inequalities
to each argument in turn can only decrease $M[x]$.
Write $z=(u,v,r,s,e,t)^\top$ for the resulting masses in groups
$1,2,3,4,5,8$. Expanding gives $M[x]\ge14+2t(2v+r+s)+G[z]$, where
\[
 G[z]=3u^2+(u-e-t)^2+\tfrac12(e^2+5t^2)
       +3v^2+r^2+s^2+(v+r+s+t)^2.
\]
For $\widehat w=(5,1,3,3,10,0)^\top$ we have
$G\widehat w=(10,10,10,10,10,12)^\top$.
Cauchy--Schwarz gives
\[
 G[z]\ge\frac{(z^\top G\widehat w)^2}{G[\widehat w]}
 \ge\frac{100}{220}=\frac5{11}.
\]
Thus $4A_6\ge14+5/11$. Equality holds at $\widehat w/22$
with a fair independent sign and the equal split above.

Return to nine groups, appending four zeros to vectors of length five.
Set
\[
 w=(5,1,3,3,10)^\top,\qquad d=(4,5,11,-7,-8)^\top,\qquad
 x_0=w/22,\quad y_0=md/5 .
\]
Keep $x_0$ fixed. Biasing the first sign independently of the
canonical word gives $y=mx_0$ and \emph{raises} the cost by
$595m^2/484$, since $N[w]=2380$. Instead use $y_0$, which for
$m>0$ favors a positive start in the first three groups and a
negative start in the next two. It is feasible for $|m|\le1/22$.
Since $N[d]=-20$, equality in \eqref{eq:six-groups} gives
\[
 c(x_0,y_0)=A_6+\tfrac14 N[y_0]=\frac{159}{44}-\frac{m^2}{5}.
\]
This already proves $D_6<A_6$.

\emph{Sharp lower bounds.}
A decrease of $M_{ij}$ by $r\ge0$ allows either sign of change
in $N_{ij}$ up to magnitude $r$, since $|y_i y_j|\le x_i x_j$.
This gives convex lower bounds that are exact at the proposed laws.
Define symmetric matrices $R,L$
by the following entries and their transposes, setting all others
to zero,
\[
 R_{16}=R_{17}=L_{16}=L_{17}=1,\quad R_{28}=R_{29}=2,\quad
 R_{3j}=\tfrac12\quad(6\le j\le9).
\]
Set $C=M-R$ and $H=N-L$. Then $4c\ge C[x]+H[y]$.

Here are all the positivity checks needed below. Put $J_9=\one\one^\top$,
$E=\operatorname{diag}(0,1,1,0,\ldots,0)$, and let $N^{(3)}$
delete row and column three of $N$. The leading principal minors are
\[
\begin{array}{l@{\quad}rrrrrrrrr}
 2(C-E-14J_9)&8&48&64&128&320&688&2272&2144&7648\\
 H+2J_9&8&48&424&404&132&190&358&617&617\\
 N^{(3)}&6&32&202&436&470&686&790&1077/2&
\end{array}
\]
For a direct calculation start with $d=1$. At each step record
the top left entry $a$, replace the trailing block $B$ by
$(aB-zz^\top)/d$, where $z$ is the column below $a$, and set
$d=a$. The recorded entries are the successive minors by the
Schur complement identity. All three matrices are positive definite
by Sylvester's criterion.

\emph{Prescribed first move.}
For $w,d$ as above, multiplication gives
\[
 Cw=318\,\one+r,\qquad Hd=-4\,\one+s,\qquad
 r=\tfrac12(0_5,1,1,13,5)^\top,\quad s=(0_5,1,1,-1,0)^\top,
\]
where $0_5$ denotes five zeros. At fixed $m$ the differences
$x-x_0,y-y_0$ both sum to zero, so the first two positivity checks
make their quadratic terms nonnegative. The linear terms in the
expansion of $C[x]+H[y]$ sum to
\[
 2\sum_{i=6}^9\left(\frac{r_i x_i}{22}
                    +\frac{m s_i y_i}{5}\right)\ge0,
\]
since $r_i\ge |s_i|/5$. The corrections $R,L$ vanish on the
first five groups, so the trial law attains this lower bound.
This proves the formula for $F_6(m)$ and gives $B_6=A_6$ at $m=0$.

\emph{Free first move.}
Now let
\[
 a=(1646,414,994,942,3292)^\top,\qquad
 b=(412,414,994,-606,-696)^\top .
\]
We claim that $x_*=a/7288$, $y_*=b/7288$ attain the minimum.
Here $y_i=x_i$ in groups two and three. To exploit these equalities,
put
\[
 \Lambda=\operatorname{diag}(0,300/414,52/994,0,\ldots,0),
 \qquad (U_{36},U_{37},U_{38},U_{39})
       =\frac1{994}(-234,-362,482,352),
\]
where $U$ is symmetric and otherwise zero. As $|U_{ij}|\le R_{ij}$,
the same entrywise argument in \eqref{eq:six-groups} gives
\[
 4c\ge A[x]+B[y],\qquad A=C-\Lambda,\quad B=N+\Lambda+U.
\]
The diagonal correction costs nothing when $|y_i|=x_i$ in the two
indicated groups. Direct multiplication gives
\[
 Aa=105324\,\one+(0_5,207,207,2143,911)^\top,\qquad Bb=0.
\]
Since $0\le\Lambda\le E$, the first positivity check gives $A$
positive definite. Thus $A[x]$ has its unique simplex minimum at
$x_*$ by expansion about $x_*$. For any $y$ subtract $(y_3/b_3)b$
without changing $B[y]$. The remaining vector has third component
zero, where the form is $N^{(3)}$ plus a nonnegative diagonal term.
The last positivity check proves $B[y]\ge0$ with equality precisely
on the span of $b$.

The pair $(x_*,y_*)$ is feasible, and equal splitting again gives
equality throughout. Its cost is $105324/(4\cdot7288)$.
Conversely, equality requires $x=x_*$, $y$ proportional to $b$,
and $|y_2|=x_2$, so $y=\pm y_*$. Equal splitting of $\{14,15\}$
is forced for each sign by its strictly positive squared imbalance.
This proves uniqueness up to reflection and gives
$|m|=518/7288$.
\end{proof}

\subsection{A strict local minimum at cap nine}\label{sec:compass-nine}

At six the gain is visible in a perturbation of the ordinary
optimum. At nine the direction of this local comparison reverses.

\begin{theorem}\label{thm:compass-nine}
The directed value at cap nine satisfies
\[
 D_9=\frac{6794465721731}{1682228899232}
 < B_9=A_9=\frac{4419535}{1094176},\qquad
 F_9(m)=A_9+\frac{610423}{838176}m^2
 \quad (|m|\le1/600).
\]
The optimal directed eight-move law is unique up to reflection
and has $|m|=30324303/1282186661$. Every directed grid law of
cost below $A_9$ satisfies
\[
 m\bigl(\Pr(01101100)-\Pr(10010011)\bigr)<0,\qquad
 |m|>\frac{252945801}{82780398175}.
\]
Here $0$ encodes a positive move and $1$ a negative move.
\end{theorem}

Here is a small example of the gain. Number the eight-move words
in binary as before. Use the following weights, divided by $129$,
on words $i$ and their reflections $255-i$.
\[
\begin{array}{c|rrrrrrrrrrrrrrr}
 i&61&62&63&91&92&93&102&103&105&106&107&108&112&113&114\\
 \midrule
 i\text{ weight}&5&6&6&4&8&0&3&9&4&5&0&0&10&6&0\\
 (255-i)\text{ weight}&1&7&7&0&3&6&0&7&0&4&4&4&8&9&3
\end{array}
\]
The first-sign probabilities are $66/129$ and $63/129$. Summing
the two meeting times for each ordered pair gives the cost
$134430/(2\cdot129^2)=22405/5547<A_9$. In particular, the bias
$1/43$ helps. The words $107,108,114$ enter through their
reflections. None of these three pairs is used by the local
minimizer constructed below.

\begin{proof}
\emph{Reduction.}
There are $128$ canonical words. Keep the following words separate,
in the indicated order within $I$,
\[
 I=(61,62,63,91,92,93,102,103,105,106,112,113),\qquad
 C=\{94,95,107,114\},\qquad t=108.
\]
Group the rest into the $19$ prefix classes in
Appendix~\ref{app:nine-arithmetic}, indexed by their least words
$i\in E$. Keep the two first signs separate in every class.
As at cap six, let $x$ be the sums of the two masses and $y$
their differences. Thus $\one^\top x=1$, $\one^\top y=m$ and
$|y_i|\le x_i$.

For classes $i,j$ take $P_{ij},O_{ij}$ to be the minima of
$2K_9(u,v),2K_9(u,-v)$ over the corresponding canonical words.
On the diagonal of $P$ use the within-class bounds proved in
the appendix. As in \eqref{eq:six-groups}, a law of cost $c$ satisfies
\[
 4c\ge M[x]+N[y],\qquad M=P+O,\quad N=P-O .
\]
Equality holds for laws on singleton classes. Put $H=M_{II}$,
$L=N_{II}$. Both matrices are positive definite. Define
\[
 \nu=\frac{4419535}{273544},\qquad
 \beta=\frac{610423}{209544},\qquad
 w=\nu H^{-1}\one,\qquad d=\beta L^{-1}\one .
\]
The following values give $\one^\top w=\one^\top d=1$ and
$w_i>|d_i|/600$ on $I$.
\begin{align*}
 273544w^\top&=(16446,25993,25993,7584,31049,7019,\\
 &\hspace{4em}5285,38601,8674,33316,41129,32455),\\
 209544d^\top&=(147614,-21847,-21847,221208,125625,-243197,\\
 &\hspace{4em}218517,-36371,167350,-254888,37365,-129985).
\end{align*}
Extend both vectors by zero outside $I$. On this support, completing
squares gives the minimum $(\nu+\beta m^2)/4$ at $(w,md)$ for
$|m|\le1/600$. The difficulty is to control all other words.

\emph{Two lower bounds from the same rows.}
Assign each $i\ne t$ two vectors $u_i,v_i$ on $I$ and two
two-dimensional vectors $r_i,s_i$. On $I$ take $u_i=v_i=e_i$,
the corresponding coordinate vector. On $C$ take $u_i=v_i$ with
\[
\begin{array}{ll}
 u_{94}=e_{62}+e_{93}-e_{61},& u_{95}=e_{63}+e_{93}-e_{61},\\
 u_{107}=e_{106}+e_{103}-e_{102},&
 u_{114}=e_{106}+e_{113}-e_{105}.
\end{array}
\]
Set $r_i=s_i=0$ on $I\cup C$. The rows on $E$ are given in
Appendix~\ref{app:nine-arithmetic}. These signed vectors serve as
coefficients of quadratic forms. The two masses in each class
are $(x_i\pm y_i)/2$.
Write
\[
 X=\sum_{i\ne t}u_i x_i,\quad Y=\sum_{i\ne t}v_i y_i,\quad
 R=\sum_{i\ne t}r_i x_i,\quad S=\sum_{i\ne t}s_i y_i .
\]
The four substitutions on $C$ leave one distinguished word, $108$.
We shall vary only its row and column in the two comparisons.

For parameters $(p,o,\ell)$ put
\[
 f=M_{It}-p e_{91}-o e_{93},\qquad
 g=N_{It}-p e_{91}+o e_{93}.
\]
Use subscripts $0$ and $*$ for the prescribed-bias and unrestricted
comparisons, respectively. Take
\begin{align*}
 (p_0,o_0,\ell_0)&=(3/4,1/4,1/2),\\
 (p_*,o_*,\ell_*)&=\left(\frac{18288554309}{10567681388},
 \frac{718075129}{2641920347},
 \frac{5446228403801419526}{20939229359677801227}\right).
\end{align*}
Define
\[
 \gamma=22-\ell_*-f_*^\top H^{-1}f_*,
 \quad(\xi_*,\zeta_*,\delta_*)=(1,0,0),\quad
 (\xi_0,\zeta_0,\delta_0)=
 \left(\tfrac12,-\tfrac25,g_0^\top d-\beta\right).
\]
Suppress the subscript for either choice. Our two forms are
\begin{align*}
 \mathcal A[x]={}&H[X]+2x_t f^\top X+(22-\ell)x_t^2
 +\gamma(R_1^2+2\xi x_t R_1)+R_2^2
 +\frac{1}{100}(\one^\top x)\sum_{i\in E}x_i,\\
 \mathcal B[y]={}&L[Y]+2y_t g^\top Y+(14+\ell)y_t^2
 +S_1^2+S_2^2+2\zeta y_t S_2\\
 &\quad +2\delta y_t(\one^\top y-y_t-\one^\top Y).
\end{align*}
Here and below $\mathcal A,\mathcal B$ also denote their symmetric
matrices. Appendix~\ref{app:nine-arithmetic} establishes, entry by entry,
\begin{equation}\label{eq:nine-comparison}
 M_{ij}-\mathcal A_{ij}\ge |N_{ij}-\mathcal B_{ij}|.
\end{equation}
Since $|y_i y_j|\le x_i x_j$, we have
$4c\ge\mathcal A[x]+\mathcal B[y]$.

On differences of equal-mass vectors the last term of $\mathcal A$
vanishes. Complete squares in $X,R_1$ and in $Y,S_2$, respectively.
For the latter completion separate $2\delta y_t\one^\top y$,
which vanishes on differences of equal-bias vectors. The remaining
coefficients of $x_t^2,y_t^2$ are
\begin{align*}
 &22-\ell-f^\top H^{-1}f-\gamma\xi^2,\\
 &14+\ell-g^\top L^{-1}g+\delta^2/\beta-\zeta^2.
\end{align*}
Indeed the linear vector in the $Y$ square is $g-\delta\one$,
and the coefficient before completing this square and the $S_2$
square is $14+\ell-2\delta$. Since $L^{-1}\one=d/\beta$ and
$\one^\top d=1$, the change from using $g$ alone is
$-2\delta+(2\delta g^\top d-\delta^2)/\beta=\delta^2/\beta$
for either choice of $\delta$.
For $*$ both coefficients are zero. For $0$ they are
\[
 \frac{76778699}{424275360}-\frac\gamma4>0,\qquad
 \frac{1460707}{3352704}-\frac4{25}>0,
 \qquad 0.5019<\gamma<0.5020.
\]
Thus both comparisons have nonnegative quadratic remainders at
fixed mass and bias. For $*$ the bias can also vary.

\emph{Small biases.}
At $(w,md)$ the two residuals
$\mathcal A_0 w-\nu\one$ and $\mathcal B_0(md)-m\beta\one$
vanish on $I\cup C$. Elsewhere their entries are
\[
\begin{array}{c|cc}
 &\mathcal A_0 w-\nu\one & \mathcal B_0(md)-m\beta\one\\
 \midrule
 t &9657/1094176 & m\,2420975/838176\\
 i\in E&1/200&m\beta(\one^\top v_i-1).
\end{array}
\]
For $|m|\le1/600$ the first residual dominates the absolute value
of the second, since $0\le\one^\top v_i\le2$. The linear terms
in the expansion about $(w,md)$ therefore sum to a nonnegative
number. The lower bound is attained on $I$, proving the formula
for $F_9(m)$. At zero bias the law is reflection invariant, so
$B_9=A_9$.

\emph{Why a larger bias is necessary.}
Expand $\mathcal A_0$ at $w$ and complete the squares in
$\mathcal B_0$ without fixing the bias. Keeping only the constant,
the linear term at $t$ and the term $2\delta_0 m y_t$ gives
\[
 4c\ge \nu+2\kappa x_t+2\delta_0 m y_t,\qquad
 \kappa=\frac{9657}{1094176},\qquad
 \delta_0=\frac{2420975}{838176}.
\]
Thus an improvement requires $x_t>0$, $m y_t<0$ and,
since $|y_t|\le x_t$, $|m|>\kappa/\delta_0$.
The two words in this class are $108=01101100$ and
$147=10010011$ in binary. Within this pair the more likely
first sign must be the less likely one overall.

\emph{Unrestricted bias.}
Put $Q=841114449616$ and $d_*=6794465721731/420557224808$.
Define $(a,b)$ by the following table, with zero entries elsewhere.
\begin{center}
\small
\begin{tabular}{r@{\quad}rr@{\qquad}r@{\quad}rr}
\toprule
$i$&$Q a_i$&$Q b_i$&$i$&$Q a_i$&$Q b_i$\\
\midrule
61&35311001634&30472255354&105&25155142096&25155142096\\
62&85445030062&-7815652178&106&53633642008&12503267330\\
63&85445030062&-7815652178&107&30404390853&-30404390853\\
91&26386082892&26386082892&108&31703044164&-31703044164\\
92&65588106794&35733512882&112&118512056642&11751152864\\
93&44210967980&-44210967980&113&93356914546&-13403989232\\
102&23267789120&23267789120&114&22247583162&-22247583162\\
103&100447667601&12224819977&&&\\
\bottomrule
\end{tabular}
\end{center}
We have $\one^\top a=1$, $|b_i|\le a_i$, and
$\one^\top b=30324303/1282186661$. The three starred parameters
were chosen to give the following identities on $I$ and $t$.
With $X_a=\sum_{i\ne t}u_i a_i$ and $Y_b=\sum_{i\ne t}v_i b_i$,
\begin{align*}
 HX_a+a_t f_*&=d_*\one,& f_*^\top X_a+(22-\ell_*)a_t&=d_*,\\
 LY_b+b_t g_*&=0,&g_*^\top Y_b+(14+\ell_*)b_t&=0 .
\end{align*}
These can be checked directly from the table. In particular
$\mathcal B_* b=0$. Since $\one^\top u_i=1$ for every $i\ne t$,
$\mathcal A_*a=d_*\one$ except on $E$, where the excess is
$1/200+\gamma a_t r_{i1}>0$ by $r_{i1}\ge-0.206$.
Expansion about $(a,b)$ now gives $4c\ge d_*$. The comparison is
exact at this law. Indeed, every decreased same-sign or
opposite-sign entry listed in the appendix has zero product of
the corresponding masses $(a_i\pm b_i)/2$. This proves the
unrestricted minimum.

\emph{Equality.}
The strict excess on $E$ forces $x_i=y_i=0$ there.
The remaining quadratic terms in the expansion of $\mathcal A_*$
are $H[X-X_a]+2(x_t-a_t)f_*^\top(X-X_a)
+(22-\ell_*)(x_t-a_t)^2$. Since their Schur complement is
$\gamma>0$, equality fixes $X=X_a$ and $x_t=a_t$.
The decrease $\ell_*>0$ in the opposite-sign diagonal at $t$
forces $|y_t|=x_t$. Reflect if necessary to get $y_t=b_t$.
Then $\mathcal B_*[y]=0$ fixes $Y=Y_b$ by positivity of $L$.

For either sign, $(X\pm Y)/2$ now gives the masses after the four
substitutions. Its coordinate at $61$ is positive for both signs
and equals the mass at $61$ minus those at $94,95$. The same-sign
decreases at $(61,94)$ and $(61,95)$ force $94,95$ to be absent.
For each pair $(102,107)$ and $(105,114)$ the corresponding
coordinate gives the difference of the two masses and the
same-sign decrease forces their product to vanish. This determines
both masses. Undoing the substitutions gives precisely $(a,b)$.
\end{proof}

\subsection{An advantage with a fair first move}\label{sec:fair-clock}

A compass lets a player use the first toss twice. It chooses a direction
and, in coordinates relative to that direction, it selects one of two
continuation laws. Here the benefit comes from pairing two laws that
tie for the ordinary minimum at a nearby cap.

\begin{theorem}\label{thm:fair-clock}
At $h=239/20$ a common orientation helps even with a fair first move,
that is, $B_h<A_h$.
\end{theorem}

\begin{proof}
We apply \eqref{eq:compass-pair} with the same pair of
relative laws at three nearby caps.

\emph{Ordinary-game inputs.}
Appendix~\ref{app:fair-arithmetic} gives the computer-assisted inputs
and the short prefix count used here. At a cap $s$ with
$11.945<s<11.95$ two ordinary laws $p,q$ both attain $A_s$.
For this pair the saving $g=O_t[p-q]/4$ is constant for $s\le t\le12$,
and
\[
 g>\frac{1}{400000},\qquad
 L:=\frac{a_{12}(p)+a_{12}(q)}2-A_{12}<\frac{1}{50000}.
\]

\emph{Why the gain persists.}
For fixed eleven-move laws each cost is affine on $[11,12]$, since
meeting times are integral. The ordinary minimum $A_t$ is therefore
concave. The excess cost of using the two ordinary laws separately,
\[
 E(t)=\frac{a_t(p)+a_t(q)}2-A_t,
\]
is convex, with $E(s)=0$ and $E(12)=L$. At $h=11.95$ we have
\[
 E(h)\le\frac{h-s}{12-s}L
 <\frac{1}{10}\,\frac{1}{50000}
 <\frac{1}{400000}<g .
\]
Indeed $h-s<0.005$ and $12-s>0.05$. By \eqref{eq:compass-pair}
the fair law costs $A_h+E(h)-g<A_h$.
\end{proof}

\subsection{Other caps and interval comparisons}

\begin{theorem}[Computer-assisted comparisons]\label{thm:finite-compass}
Among integer caps $1\le h\le13$ the only strict savings $D_h<A_h$
occur at six and nine. For real caps,
\begin{align*}
 A_h-D_h &>10^{-8} && (11.9407\le h\le11.9775),\\
 A_h-B_h &>10^{-8} && (11.9444\le h\le11.9620).
\end{align*}
At $11.95$ the unrestricted saving $A_h-D_h$ exceeds $14\cdot10^{-6}$.
\end{theorem}

\begin{proof}
Theorems~\ref{thm:compass-six} and~\ref{thm:compass-nine} settle
six and nine. For the other integers the separate supplement
in \texttt{anc/finite-clock} certifies the minima by quadratic
comparisons covering all words. The file \texttt{integer.md} gives
the comparisons and \texttt{verify.py} replays the checks.

On eleven-move words, integer meeting times give
$K_{11+t}=(1-t)K_{11}+tK_{12}$ for $0\le t\le1$.
Thus $A_{11+t}$ is concave as a minimum of affine functions.
The fractional comparison in \texttt{fractional.md} certifies
\[
 A_{11+c}>4.1769023960819478,\qquad
 c=0.947278000525965081274179144733.
\]
Join this lower bound to the exact endpoint values by chords.
On each stated interval subtract the affine cost of a fixed
directed law on 90 words from the resulting lower bound.
The differences exceed $10^{-8}$ at both ends and at $11+c$,
hence throughout. The second law starts fairly. Evaluation at
$11.95$ gives the stated unrestricted margin.
\end{proof}

Theorem~\ref{thm:fair-clock} uses the ordinary comparisons at
the nearby tie and at twelve. It needs neither of the directed
trials used for the intervals. Whether a compass lowers the
infinite-horizon value $V$ remains open.

\section{Verification of the numerical results}\label{sec:reproducibility}
\subsection{Ordinary-game bounds}
The numerical files form a separate verification supplement.
Paths beginning with \texttt{anc/} refer to that supplement.
The manuscript, verification code and independent upper certificate
are in \citet{VerificationV5}, release v5.1.0,
\href{https://doi.org/10.5281/zenodo.25936955}{doi:10.5281/zenodo.25936955}.
The \href{https://github.com/Duke1968/rendezvous-line-verification/blob/v5.1.0/v5/README.md}{download guide}
links all sixteen lower-bound archives and their checksums.
The verification of the replacement table and the support tests
is described below. The full upper certificate is specified in
Section~\ref{sec:response-check}. Theorem~\ref{thm:fair-clock} uses the local
finite-clock supplement in Appendix~\ref{app:fair-arithmetic}.
It needs neither of the numerical archives for the infinite game.

To check the lower bound, run the support and continuation checks below.
Let \texttt{v5} be the directory in the tagged source and
\texttt{assets} a directory containing the files listed in
\texttt{anc/SHA256SUMS.txt}. From the manuscript source run
\begin{verbatim}
python3 -B anc/replay_lower.py v5 assets
\end{verbatim}
The driver checks the numerical inputs by digest and works in
a temporary copy. It supplies the hypothesis $V\le\Lambda$ to
the lower tests. The script \texttt{conditional\_planes.py}
recomputes the minima of all 46 planes at that threshold.
The separate \texttt{anc/verify\_v5.py} checks the case split,
restart correction and endpoint arithmetic.

\begin{table}[ht]
\small\centering
\caption{Checks for the ordinary lower bound.}\label{tab:replay5}
\begin{tabular}{@{}lp{0.61\linewidth}@{}}
\toprule
Directory or file & Certificate calculation\\
\midrule
\texttt{opening.py}, \texttt{trials.py} & Comparisons in Table~\ref{tab:screen5}\\
\texttt{tree/} & Expansion, messages and two decodings of 183 archives\\
\texttt{dual/kernel.py}, \texttt{screen.py} & Positive definiteness
and interval restrictions\\
\texttt{dual/limb.py}, \texttt{columns.py} & Residual estimates,
mass tests and group contributions\\
\texttt{dual/join.py} & Rounding surplus and strict estimate $J>C$\\
\texttt{dual/alternate.py}, \texttt{secondary.py} & Scalar and
conditional terminal comparisons\\
\texttt{dual/verify\_planes.py} & Final covering and lower estimate\\
\bottomrule
\end{tabular}
\end{table}

The driver starts from the supplied opening and directed-price
inputs. It verifies their use in the inequalities without repeating
the search for directions or regenerating every intermediate
conditional table from the walks.

\subsection{Continuation prices and opening support}

The \href{https://github.com/Duke1968/rendezvous-line-verification/blob/v4.0.0/v4/README.md}{verification guide}
contains the driver, checksums and exact endpoints. The numerical
inputs are separate assets of the following release.
\begin{center}
\small\url{https://github.com/Duke1968/rendezvous-line-verification/releases/tag/v4.0.0}
\end{center}
Download
\href{https://github.com/Duke1968/rendezvous-line-verification/releases/download/v4.0.0/verify_v4.py}{\texttt{verify\_v4.py}}
into a clean directory. Its SHA-256 digest is
\begin{center}
\small\texttt{0ceee2d69e364c7bac2c41bca30dce9c1ea5b16b6c5c987caf8e708248a6f0e6}.
\end{center}
To check the comparison law, continuation prices and support, run
\begin{verbatim}
python3 -B verify_v4.py --download
\end{verbatim}
The four archives total about 3.75 GB. The program checks each
digest, unpacks the code and small inputs in a temporary directory,
and reads the large trees one node at a time. The expected last
line is \texttt{PASS full}. 

\begin{table}[ht]
\centering\small
\caption{Map of the standalone verification code in
\texttt{line-v4-checks.zip}.}\label{tab:replay}
\begin{tabular}{@{}ll@{}}
\toprule
Files & Calculation\\
\midrule
\texttt{upper.py}, \texttt{pairs.cpp} & Private strategy and renewal bounds\\
\texttt{kernel.py}, \texttt{gram.cpp} & Physical clocks, stationary matrices and finite cap\\
\texttt{start.py} & All nine-bit openings through the 747-word domain\\
\texttt{tree.py} & Node matrices, transfers and residuals\\
\texttt{screen.py} & Conditional tests and charges on a common law\\
\texttt{replace.py} & Compulsory words and conditional replacement\\
\texttt{verify.py} & Composition, final domain and rational enclosure\\
\bottomrule
\end{tabular}
\end{table}

The full run uses Python 3.11 or later, NumPy and a C++17 compiler
with signed 128-bit arithmetic on a little-endian 64-bit Unix
system. Keep assertions enabled. The verification uses integer
and rational arithmetic. In particular the prices and Gram factors
in the tree are represented with denominators $2^{44}$ and $2^{39}$.
To test $B-FF^\top$ the code multiplies each stored price by
$2^{34}$ before subtracting products of stored factors. Magnitudes
below $2^{56}$ and $2^{43}$ for the stored entries and an inner
dimension at most $2^{13}$ keep the calculation within signed
128 bits. The supporting-plane products have two operands below
$2^{53}$ and inner dimension at most $2^{13}$. Longer rational
calculations use Python integers. In the renewal calculation
each weighted average uses two factors at most $2^{24}$ and
a duration numerator bounded by $30\cdot2^{58}$.

The computer-assisted part verifies proposed inequalities and a
feasible policy. The optimization programs used to find those
witnesses are unnecessary for the proof. The analytic results
in Appendices~\ref{sec:value}--\ref{sec:integral} do not require
the numerical certificates.

\subsection{Verification of the history-dependent law}
\label{sec:response-check}
The file \texttt{anc/response.json} gives the SHA-256 digest of
\texttt{line-v5-tie-upper.zip} and the exact rational charges.
The digest, split across two lines, is
\begin{center}\small\ttfamily
d972fa1bd44138304d37ca89570cdc07\\
fd8fdcf9ed16dc9432a5dcd7cb9a1bdc
\end{center}
From the source directory, with the archive in its parent, run
\begin{verbatim}
python3 -B anc/verify_upper.py ../line-v5-tie-upper.zip
\end{verbatim}
The driver checks the archive digest and the display arithmetic.
It uses Python 3.11 or later, NumPy and a C++17 compiler.
The full run regenerates two integer evaluations. Adding
\texttt{--audit} reuses their saved charges for a shorter check.

The archive gives the word counts in \texttt{paths/}, the class
map in \texttt{labels.txt}, the multipliers in \texttt{fitted.json}
and the continuation parameters in \texttt{fine-choices.json}.
The documents \texttt{PROOF.md}, \texttt{POLICY.md} and
\texttt{REFINEMENT.md} specify the splits and class convention.
One evaluator propagates half-gaps, while the other computes
relative positions and the probabilities of the complementary
moves. Both check the ordered pairs at the class boundary and
agree on the integer sums by class and time.

For the terminal charge, aggregate $D'_A,M'_A$ by class and
switch time. Before multiplying by $k_A^2/(4Z^2)$, round the
fourfold price up to the next multiple of $2^{-40}$, leaving
exact multiples unchanged. The two sums in the proof of
Proposition~\ref{prop:response} are checked by integer arithmetic.
The analytic bound on all subsequent moves uses
Lemma~\ref{lem:order-tail}.

\appendix
\section{A convergent series and a strategy attaining the value}\label{sec:value}

\subsection{Counting signed meetings}

For a fixed integer $h\ge2$ use $n=h^2+1$, $d=d_h=2n(n-1)$ and
$q=n(h-2)$. Let $\mathcal T_h$ be the $2^q$ ordered tables of $n$
canonical words of length $h-1$. Rows may repeat. For a table
$w=(w_i)$ write
\[
 \tau_{ij}^{sr}=\min\bigl(\{1\le t<h:sX_{w_i}(t)-rX_{w_j}(t)=2\}
                  \cup\{h\}\bigr),\qquad
 S(w)=\sum_{i<j}\sum_{s,r=\pm1}\tau_{ij}^{sr}.
\]
Define
\begin{equation}\label{eq:integer}
 I_h=\sum_{w\in\mathcal T_h}2^{dh-S(w)},\qquad
 b_h=\lfloor\log_2 I_h\rfloor,\qquad \ell_h=h-b_h/d .
\end{equation}
The index $b_h$ is one less than the binary length of $I_h$.
At $h=2$ there is one table. For each pair one orientation costs
one and three cost two. Thus $I_2=2^{10}$ and $\ell_2=7/4$.

\begin{theorem}[Value and attainment]\label{thm:main}
There exists a common private strategy $\pi_*$ such that
\[
 \boxed{\displaystyle
 \mathbb E_{\pi_*\otimes\pi_*}T
 =V=\frac74+\sum_{k=1}^{\infty}
       \bigl(\ell_{2^{k+1}}-\ell_{2^k}\bigr).}
\]
The series converges absolutely. For every $h\ge2$, a finite
construction gives a legal strategy of mean $M_h$ satisfying
$\ell_h\le V\le M_h\le\ell_h+125/(4h)$.
\end{theorem}

\paragraph{A two-word example.}
At $h=3$ each of ten labels carries either $++$ or $+-$.
Two equal words have four capped times $1,3,3,3$. Unequal words
also meet in one of the parallel orders at time two, giving
$1,2,3,3$. Thus a table with $x$ copies of $++$ has $x(10-x)$
unequal pairs, each contributing a further unit to the exponent.
Consequently
\[
 I_3=2^{90}\sum_{x=0}^{10}\binom{10}{x}2^{x(10-x)},\qquad
 2^{123}\le I_3<2^{124},\qquad \ell_3=3-\frac{123}{180}=\frac{139}{60}.
\]
The binomial factor counts assignments of the ten labels. Ignoring
these multiplicities would change the coefficient.

\begin{lemma}[Removing and restoring equal labels]\label{lem:table}
For every $h\ge2$, $\ell_h\le A_h$. A specified empirical law
$\nu_h$ on $n$ labelled rows satisfies
$a_h(\nu_h)\le\ell_h+5/(4h)$.
\end{lemma}
\begin{proof}
Every exponent $dh-S(w)$ is at most $b_h$. Sample the rows
independently from any common law $\mu$. Distinct labels give
independent samples even if the realized words coincide. Hence
$\mathbb E S(w)/d=a_h(\mu)$ and $\ell_h\le A_h$.
Also $I_h\le 2^{q+dh-d}$ and $q<d$, so $\ell_h>0$.

Fix the free signs in row order. At each position retain the half of
the current tables carrying the larger sum of weights, taking minus
on ties. The final table has weight at least $2^{-q}I_h$, whence
$S(w)/d\le\ell_h+q/d$. Each player now draws one label privately
and uniformly. The two draws agree with probability $1/n$. In that
case at least one sign pair meets on the first move. Thus
\[
 a_h(\nu_h)\le(1-1/n)(\ell_h+q/d)+\frac{3h+1}{4n}
 \le\ell_h+\frac5{4h},
\]
using $q/d=(h-2)/(2h^2)$. A continuation after the last recorded
move has no effect on this calculation.
\end{proof}

\subsection{From a capped mean to a legal full strategy}

Follow $\nu_h$ through a fixed time $j<h$. On survival retrace the
path in reverse time, negating its increments. The joint positions
then traverse the original pairs backwards and cannot give a new
meeting. After $j$ more moves the players are home and can use the
mean-six fallback. The resulting mean is exactly
$a_j+(j+6)s_j$, with $a_j,s_j$ evaluated under $\nu_h$. The
identity
\begin{equation}\label{eq:average-cut}
 \sum_{j=0}^{h-1}\{a_j+(j+6)s_j\}=(h+5)a_h
\end{equation}
follows by counting each $s_i$ on the left. Both players can agree
on the first minimizing cut before play. The cut uses no shared randomness.
As $j=0$ is allowed, the resulting mean $M_h$ satisfies
\[
 V\le M_h\le\min\{6,(1+5/h)a_h\}\le a_h+30/h.
\]
Together with Lemma~\ref{lem:table} this gives the computable enclosure
\begin{equation}\label{eq:basic}
 \ell_h\le V\le M_h\le\ell_h+\frac{125}{4h}.
\end{equation}
The partial sum in Theorem~\ref{thm:main} through index $k$ is
$\ell_{2^{k+1}}$. Equation~\eqref{eq:basic} bounds the absolute
increments by a summable geometric sequence. This proves the
identity for $V$ and the finite construction.

\subsection{A single attaining law}\label{sec:attain}

The selected finite tables need not converge as strategies.
We give a separate selection that specifies a single behavioural law.

Index nonempty canonical histories by $i=0,1,\dots$ in order of
length, plus before minus within a length. At history $i$, encode the
conditional plus probability by binary digits $j=1,2,\dots$, allowing
either expansion at a dyadic rational and all ones at one. Read the
pairs $(i,j)$ in increasing order of $i+j$, breaking ties by $i$.
For $k\ge1$, a string $a$ of $k$ digits gives closed intervals $[L_i,H_i]$
by filling unread digits with zeros or ones. Define lower masses
\[
 m_a(+)=1,\qquad m_a(u+)=m_a(u)L_i,\qquad
 m_a(u-)=m_a(u)(1-H_i)
\]
at history $u$ of index $i$. A completely unread coordinate gives
zero to both children. Let $c(u,v)$ count the sign pairs surviving
two equal-length histories. Keep the string if
\begin{equation}\label{eq:branch}
 1+\frac14\sum_{t\ge1}\sum_{|u|=|v|=t}c(u,v)m_a(u)m_a(v)
 \le U_k:=\min\left(\{6\}\cup
 \left\{\ell_h+\frac{125}{4h}:2\le h\le2+\lfloor\log_4 k\rfloor\right\}\right).
\end{equation}
This is a finite rational test. The lower masses increase under
extension, and $U_k$ decreases to $V$. A prefix of any optimal law
passes, by the survival formula and~\eqref{eq:basic}. Every level
therefore has a passing string, and the parent of a passing string
passes as well.

Take the lexicographically first passing string of length $k$ with
$0<1$. At each fixed depth its prefix is nondecreasing in finite
lexicographic order and hence stabilizes. The limiting digits
specify $\pi_*$, using private uniforms at its successive histories.
All its finite digit prefixes pass. Their lower cylinder masses
increase to the true masses, so monotone convergence in
\eqref{eq:branch} gives $J(\pi_*)\le V$. This completes the proof of
Theorem~\ref{thm:main}. The limit specifies probabilities even when
one cannot decide at a finite stage that a digit has stabilized.

\section{Tail control and the leading error}\label{sec:rate}

The elementary estimate in~\eqref{eq:basic} suffices to compute $V$.
To identify the leading error, we need more control of the tail than
retracing alone provides. Put
\[
 p=77/47,\qquad \lambda=11/25,\qquad \kappa=4999/5000.
\]
\begin{theorem}[Uniform cap estimate]\label{thm:uniform}
For every common grid law $\mu$ and every integer $H\ge1$,
\[
 (V-a_H(\mu))_+=O(H^{-p}),\qquad
 a_H(\mu)\le V\ \Longrightarrow\
 \mathbb E_\mu(T\wedge H)^{p+1}\le6\cdot6480004^{2p}.
\]
The constant in the first estimate is independent of $\mu$.
In particular $V-A_H=O(H^{-p})$ and every optimal grid law
has a finite moment of order $124/47$. By Theorem~\ref{thm:rigidity}
this moment conclusion holds for every optimal continuous path law.
\end{theorem}

\subsection{Two legal continuations}

Fix $\mu$ throughout. Use $r_j=V-a_j(\mu)$ and $s_j=s_j(\mu)$.
On survival the physical separation is $2+2g_j$. The path $g$
starts at zero and has increments in $\{-1,0,1\}$. Its first
visit to $-1$ is the meeting. For $j<T$ let
$\tau_j=\min(\{i\le j:g_i>g_j\}\cup\{j\})$.
We claim that for all $j\ge1$,
\begin{align}
 r_j&\le2\mathbb E[g_j\1_{\{T>j\}}]+(8\sqrt{j+1}+12)s_j,
       \label{eq:order}\\
 r_j&\le\mathbb E[\tau_j\1_{\{T>j\}}]+6s_j.\label{eq:negate}
\end{align}
For~\eqref{eq:negate} each player negates the first $j$ moves in
their original order. At replay tick $i$ the half-gap is
$1+g_j-g_i$. If the players fail to meet they are both home and
can start the fallback. Neither player needs to know $g$.

For~\eqref{eq:order}, at every continuation tick use the
\emph{unconditional} law $q$ of a physical word, including its fair
orientation, extended on counterfactual histories after contact.
Order positive-mass words by cumulative displacement at all past
times. For the left word $u$ and right word $v$, survival is exactly
$u\le v$, by the even-gap property. Put
\[
 c=\sum_u q(u)^2,\qquad
 D=\mathbb E[(1+g_j)\1_{\{T>j\}}].
\]
Initially the strict comparable pairs have weight $s_j-c$.

A down-set contains every predecessor of each of its elements.
We will choose a down-set whose outgoing comparisons carry at least
half the weight of all strict comparisons. We use the half-cut theorem of
\citet[Theorems 1.1 and 2.1]{LinialShoshani}. We include the
weighted argument to explain the reflection constraint. For a finite
partially ordered set with masses $q(u)$ put
\[
 b(u)=\sum_{v>u}q(v)-\sum_{v<u}q(v).
 \qquad\text{Then}\qquad
 \sum_u q(u)|b(u)|\ge\sum_{u<v}q(u)q(v).
\]
For unit masses, induct on the number of strict comparisons. With
none the assertion is immediate. Choose a maximal chain containing
a strict comparison. Along it the integer balances decrease strictly
from positive to negative. Delete the comparison between consecutive
elements straddling zero, or both adjacent comparisons if the chain
contains a zero balance. Transitivity is preserved since each deleted
pair has no intermediate element. The absolute balances of the two
outer elements each decrease by one. A middle zero stays zero.
Thus the left side decreases by two and the right side by at most
two. This proves the induction. Replace each element by mutually
incomparable copies, preserving comparisons between classes, to obtain
integer masses. Homogeneity and continuity give real nonnegative masses.

On the positive-mass support $b$ decreases strictly along each strict
comparison. Reflection reverses the order and negates $b$. It has no
fixed word of positive length. Form a down-set from all positive
balances and one member of each reflected pair of zero balances.
For this set $B$, all comparisons with both ends in $B$ cancel in
$\sum_{u\in B}q(u)b(u)$. There are no incoming comparisons. The
outgoing weight is therefore $\frac12\sum_u q(u)|b(u)|$, at least
half the current probability of strict comparability.

Give members of the down-set velocity $+1$ and the rest velocity $-1$.
This rule is odd under reflection and hence implementable in the
private coordinates. No live pair moves apart. The expected surviving
half-gap drops by the cut weight, counting a contact as zero.
Distinct histories remain distinct, so the collision probability
does not change. Repeat for $k$ ticks, recomputing the down-set, and
then run one freshly reflected four-step fallback block. A failed
block restores the gap, and splitting every private history into two
equiprobable extensions halves its collision probability.

Repeat this schedule. Summing the decreases shows that the expected
time spent on these cut moves is at most $2D+2kc$, since the collision
terms sum to $k\sum_{\ell\ge0}2^{-\ell}c$. Each four-step block
starts with survival probability at most the average over the
preceding $k$ ticks. Thus the whole expected continuation charge is
at most
\[
 (1+4/k)(2D+2kc)\le2D+8\sqrt{Dc}+10c,
 \qquad k=\lceil2\sqrt{D/c}\rceil .
\]
The estimates hold for finite numbers of blocks and then by monotone
convergence. Use $0<c\le s_j$ and $D\le(j+1)s_j$ to obtain
\eqref{eq:order}.

\subsection{A weighted excursion inequality}

For a nonnegative 1-Lipschitz function $f$ on $[0,L]$ vanishing
at the endpoints, define
\[
 \sigma_f(y)=\inf\{t:f(t)>y\},\quad
 \tau_f(t)=\min\{t,\sigma_f(f(t))\},\quad
 q_f(t)=2\lambda f(t)+(1-\lambda)\tau_f(t).
\]
\begin{lemma}\label{lem:excursion}
For every $0\le b\le L$,
$\int_0^b t^{p-1}q_f(t)\,dt
 \le\kappa\int_0^b t^{p-1}(L-t)\,dt$.
\end{lemma}
\begin{proof}
Scale to $L=1$ if $L>0$. Replace $f$ by
$e(t)=\min\{\max_{u\le t}f(u),1-t\}$.
This increases the function and preserves every first strict
upcrossing time, since $f(u)>y$ implies $1-u>y$.
Thus $q_e\ge q_f$. Write $P=\max e$. The envelope is nondecreasing
up to $1-P$, then equals $1-t$. On the first part $\tau_e(t)=t$,
so $q_e(t)-\kappa(1-t)$ is increasing. On the second part
$\tau_e(t)\ge1-t$ by the speed bound and the difference is
nonnegative. The integrated difference attains its maximum at an
endpoint. It suffices to check the whole interval.

For $0<y<P$ write the inverse ascent as
$a(y)=\sigma_e(y)=y+B(y)$. The speed bound gives $B$ nondecreasing
and $0\le B\le1-2P$. Integration over levels gives
\begin{align*}
 \int_0^1t^{p-1}e(t)\,dt
 &=\frac1p\int_0^P\big[(1-y)^p-a(y)^p\big]\,dy,\\
 \int_0^1t^{p-1}\tau_e(t)\,dt
 &=\frac{(1-P)^{p+1}}{p+1}+\int_0^P(1-y)^{p-1}a(y)\,dy .
\end{align*}
Take a constant $A\in[0,1-2P]$ maximizing the combined expression
among constant choices for $B$. By concavity the gain from replacing
$A$ by $B(y)$ is at most
\[
 \int_0^P \big[-2\lambda(y+A)^{p-1}+(1-\lambda)(1-y)^{p-1}\big]
                 (B(y)-A)\,dy .
\]
The factors are oppositely monotone. Their integral is bounded by
the product of their integrals divided by $P$, which is nonpositive
by the first-order condition at $A$, including boundary optima.
The case $P=0$ follows directly from the zero function.

For constant $A$, set $z=(A+P)/(1-P)$. Differentiating the two
integrals at fixed $A$ gives the sign of
$2\lambda(1-z^p)/(1-z)-(1-\lambda)p$ for $0<P<(1-A)/2$.
This expression increases with $P$, so the maximum is at an endpoint.
The case $P=0$ is included by taking $A=1$. At $P=(1-A)/2$ the path
waits until $A$, then rises and falls at unit speed. Dividing its
integral by $1/[p(p+1)]$ gives
\[
 F(A)=1+\lambda+(1-\lambda)(p+1)A+2\lambda A^{p+1}
        -2(1+\lambda)((1+A)/2)^{p+1}.
\]
The sign of $F''$ is that of
$2\lambda(2A/(1+A))^{p-1}-(1+\lambda)/2$, changing once from
negative to positive, and $F'(1)=0$.
At $a=.198$ and $b=.199$ one has $F'(a)>0>F'(b)$ and $F''(b)<0$.
Therefore the maximum lies in $[a,b]$ and is bounded by the
tangent at $b$ evaluated at $a$. For a reproducible rational
check, the floors of $10^{10}x^{77/47}$ for
$x=a,(1+a)/2,b,(1+b)/2$ are respectively
\[
 704251981,\quad4318757676,\quad710088512,\quad4324665269.
\]
Each is checked by raising adjacent integers to power 47.
Collecting the coefficients of $b^p$ and $((1+b)/2)^p$ in the
tangent before substituting the interval endpoints gives
$F(b)+(a-b)F'(b)\le5873638614360429/5875000000000000<\kappa$.
\end{proof}

\subsection{The same cutoff on both sides}

\begin{proof}[Proof of Theorem~\ref{thm:uniform}]
For a complete gap path meeting at tick $m$, put
$R_N(m)=\sum_{j=1}^N j^{p-1}(m-j)_+$.
The gap just before meeting is $g_{m-1}=0$. Interpolate the
discrete envelope $\min\{\max_{i\le j}g_i,m-1-j\}$ on $[0,m-1]$.
At the integers the envelope dominates the gap. The first
strict crossing of any level occurs at the same integer for
both sequences, since $g_i\le m-1-i$. Raising the level from
$g_j$ to the envelope at $j$ can therefore only delay replay.
Linear interpolation puts a finite first crossing within one
tick of the corresponding discrete one. Taking the minimum
with $j$ preserves this error bound, also when no crossing occurs.

The envelope $e$ rises and then falls, with total variation at
most $m$. Its replay time increases up to descent and then
decreases, with total variation at most $2m$. Thus $q_e\le m$
and its variation is at most $2m$. The product inequality for
variation gives a bound $3m^p$ for $t^{p-1}q_e(t)$, hence also
for the unit-mesh right-sum error.
The time correction adds at most $m^p$. On $[j-1,j]$,
$t^{p-1}(m-1-t)\le j^{p-1}(m-j)$. Lemma~\ref{lem:excursion}
up to $\min(N,m-1)$ gives
\[
 \sum_{j\le N,\ j<m}j^{p-1}
 (2\lambda g_j+(1-\lambda)\tau_j)\le\kappa R_N(m)+4m^p .
\]

Take $a_H\le V$, $H\ge3$, $m=T\wedge H$ and
$N=\lfloor(H-1)/2\rfloor$. On $T\ge H$ retain the path through
$N$, then decrease to zero, wait through $H-1$ and step to $-1$.
This completes only the scalar path estimate, since
$g_N\le N\le H-1-N$ and the left side uses no later data.
Write $B=\sum_{j\le N}j^{p-1}r_j$, $X=\mathbb E m^{p+1}$ and
$Y=\mathbb E m^{p+1/2}$. As
$r_j=\mathbb E(m-j)_++r_H$, we have $\mathbb E R_N(m)\le B$.
Combine~\eqref{eq:order} and~\eqref{eq:negate} with weights
$\lambda,1-\lambda$ and sum. Using
$\sum_{j<m}j^\alpha\le m^{\alpha+1}/(\alpha+1)$ for $\alpha\ge0$ gives
\[
 (1-\kappa)B\le
 \left(4+\frac{8\lambda\sqrt2}{p+1/2}
           +\frac{12\lambda+6(1-\lambda)}p\right)Y<12Y .
\]
Integrating $t^{p-1}(m-1-t)$ through $(m-1)/3\le N$ and bounding
each unit interval by the corresponding summand gives
\[
 R_N(m)\ge (m-1)^{p+1}\int_0^{1/3}v^{p-1}(1-v)\,dv
 \ge (m-1)^{p+1}\frac23\int_0^{1/3}v\,dv
 =\frac{(m-1)^{p+1}}{27},
\]
because $1<p<2$. Therefore
$X\le4(27B+1)\le6480004Y$. H\"older's inequality gives
\[
 Y\le(\E m)^{1/(2p)}X^{1-1/(2p)}
   \le 6^{1/(2p)}X^{1-1/(2p)} .
\] This proves the claimed
moment bound, also immediate for $H\le2$. Finally
$B\ge r_H N^p/p$ gives the rate. When $a_H>V$ the positive part
vanishes. Apply monotone convergence for an optimal grid law.
\end{proof}

\begin{corollary}[Leading correction]\label{cor:pole}
With $\beta=77/62$ one has
\[
 \ell_h=V-\frac{h-2}{2h^2}+O(h^{-\beta}),\qquad
 \mathcal D(z):=\sum_{k\ge1}z^k(\ell_{2^{k+1}}-\ell_{2^k})
   =\frac{z}{4(2-z)}+R(z),
\]
where $R$ is analytic on $|z|<2^\beta$. The first pole is simple
with residue $-1/2$.
\end{corollary}
\begin{proof}
For any table cap its charges at $t=\lceil h^{47/62}\rceil\le h$.
Restoring its equal-label pairs costs at most $t/n$.
Theorem~\ref{thm:uniform} thus gives
$S(w)/d\ge V-O(t^{-p}+t/h^2)$.
Counting all $2^q$ tables yields $\ell_h\ge V-q/d-O(h^{-\beta})$.

Conversely sample $n$ independent rows from an optimal law. For row $i$
let $R_i$ be the last contact time incident to it over all signed
orders, truncated at $h-1$. Every sign after $R_i$ in that row is
free without altering any capped charge. Indeed an order still live
through $h-1$ fixes both its rows in full. Thus
$b_h\ge dh-S(w)+q-\sum_i(R_i-1)$.
The expected normalized charge is at most $V$. By the moment bound
$\mathbb E R_i\le[4(n-1)\mathbb E T^{p+1}]^{1/(p+1)}=O(h^{47/62})$,
using the sum of the incident moments to bound the maximum.
Averaging proves the reverse inequality. The leading dyadic
increment is $2^{-k}/4$, giving the stated pole.
\end{proof}

\section{Optimal decisions after a private history}\label{sec:optimal}

There are two continuation problems. In designing a common strategy
we can change both players' future decisions. Against a fixed opponent
we can change only one player's decisions. The first problem determines
a table of probabilities. The second identifies the actions that must
tie at every occupied history where that table randomizes.

\subsection{The common continuation}

Let $\mathcal U_t$ be the canonical words of length $t\ge1$. The state $q$ is
their distribution under the common rule along the hypothetical path
of no meeting, before conditioning on survival. Write $[u]$ for the
prefix cylinder and $\mu[u]$ for its mass. If $c(u,v)$ counts the
orientation pairs surviving through $t$, the survival probability is
\[
 s_t(q)=\tfrac14\sum_{u,v\in\mathcal U_t}q_uq_v c(u,v)>0.
\]
Indeed, both equal orientations survive on the diagonal. Given survival,
the probability of the pair $(u,v)$ is $q_uq_v c(u,v)/(4s_t(q))$.
A player's private prefix singles out one row of this distribution.
Conditional on that prefix, survival is independent of the player's
remaining private word. Hence a simultaneous prescription
$x\in[0,1]^{\mathcal U_t}$ of next-plus probabilities acts by
\[
 D(q,x)_{u+}=q_u x_u,\qquad D(q,x)_{u-}=q_u(1-x_u).
\]
A player at $u$ uses only $x_u$. The state and the prescription
are fixed before play. Choices at null histories are arbitrary.

\begin{theorem}[Common Bellman equation]\label{thm:common-bellman}
Write $\mu_t$ for the length-$t$ marginal of $\mu$. The functions
$W_t(q)=\min_{\mu_t=q}\sum_{j\ge t}s_j(\mu)$ are the unique solution of
\[
 W_t(q)=s_t(q)+\min_x W_{t+1}(D(q,x)),\qquad
 0\le W_t(q)\le(t+6)s_t(q).
\]
For $s_t(q)>0$, the least remaining mean given survival,
averaging over the private histories under $q$, is
$W_t(q)/s_t(q)$. In particular
$V=1+W_1(\delta_+)$. A common table is optimal precisely when
it takes minimizing prescriptions at all states it visits from
$\delta_+$. With terminal value $W_H^H=0$ and the same backward recursion,
\begin{equation}\label{eq:state-cut}
 0\le W_t(q)-W_t^H(q)\le\frac{t+5}{H-t}W_t^H(q)
 \le\frac{(t+5)(t+6)}{H-t}s_t(q),\qquad H>t .
\end{equation}
\end{theorem}
\begin{proof}
Compactness and lower semicontinuity give attainment. Splitting by the
next marginal gives the recursion. Retracing to the start and using
fresh reflections of the mean-six fallback gives the upper bound,
even with the orientation bias induced by survival. In a minimizing
capped continuation, cut at $j\in\{t,\ldots,H-1\}$ and use this fallback
after retracing. The cost from $t$ is
$\sum_{i=t}^{j-1}s_i+(j+6)s_j$. Summing over cuts gives
$(H+5)W_t^H(q)$, so the cheapest cut proves~\eqref{eq:state-cut}.

Thus $W_t$ is continuous as a uniform limit of continuous finite minima.
Any solution in the stated bounds dominates every finite recursion.
Along a minimizing continuation for $W_t$ its terminal contribution
is at most $(H+6)s_H\to0$, since survival is decreasing and summable.
This proves uniqueness. Along successive minimizing prescriptions
the partial costs are bounded by $W_t$, hence the continuation is
optimal. Conversely any strict slack would permit an improvement by
replacing the common continuation.
\end{proof}

\subsection{Selecting all probabilities together}

The following finite minimizations recover the same strategy $\pi_*$
as Section~\ref{sec:attain}. In that section's ordering, write $\omega_k$
for the $k$th digit of the entire table and
$C_n(\omega)=\sum_{k=1}^n 2\omega_k3^{-k}$. Its limit $C(\omega)$ is continuous and
strictly increasing in lexicographic order, since a first difference
outweighs the remaining tail. Every optimal encoding passes all the
tests in~\eqref{eq:branch}. Thus the limiting encoding $\omega^*$ there
minimizes $C$ uniquely among optimal encodings.

\begin{proposition}\label{prop:joint-selection}
Write $a_H(\omega)$ for the capped cost of the law encoded by $\omega$.
For $H\ge3$ use $H$ binary digits at every history of lengths
$1,\ldots,H-2$, filling all other digits with zeros. On this finite set let
$\omega^{(H)}$ minimize
\[
 a_H(\omega)+z_H C_{H-2}(\omega),\qquad z_H=1/\lfloor\sqrt H\rfloor .
\]
Then $\omega^{(H)}\to \omega^*$ coordinatewise. In particular the resulting
probabilities converge simultaneously at every fixed history, with
zero plus probability at null histories of $\pi_*$.
\end{proposition}
\begin{proof}
The specified histories and digits include the first $H-2$ digits in the given order.
Truncating $\omega^*$ preserves these digits and changes the capped cost
by at most $e_H=H(H-1)2^{-H}$. Indeed, couple the two rules with the
same private uniforms. The probability of a discrepancy
for at least one player by time $j$ is at most $2j\,2^{-H}$. Comparing the
minimizer with this truncation gives
\[
 a_H(\omega^{(H)})\le V+e_H+z_H,\quad
 C(\omega^{(H)})\le C(\omega^*)+3^{-(H-2)}+(V-A_H+e_H)/z_H .
\]
The last quotient vanishes by Theorem~\ref{thm:uniform}. Every
accumulation point is optimal by continuity of each fixed capped cost,
and has code at most $C(\omega^*)$. Uniqueness of the least encoding gives
convergence. Clearing a null row costs nothing and lowers the code
if any digit there is positive.
\end{proof}

\paragraph{Certifying an action shared by all optima.}
At a history $u$ of length $t$, consider a rational open interval
$(l,r)$. To exclude $x_u\le l$ or $x_u\ge r$, minimize $a_H$ separately
under $q_{u+}\le l q_u$ or $q_{u+}\ge r q_u$, using cylinder masses
and $H>t+1$. Omit an alternative impossible in $[0,1]$.
The constraints allow either feasible alternative at a null row.
Each minimum is rational and computable by enumerating faces of the
rational mass polytope and solving the linear stationarity equations
on their affine hulls. Indeed a minimizer is interior relative to
some face, and any two stationary points there have equal quadratic
value by restriction to their joining line. Rational linear feasibility
supplies a rational representative. If every retained minimum exceeds a certified
upper bound on $V$, the interval contains every optimal action.
Conversely, if it does, each nonempty closed alternative has full
minimum strictly above $V$ by compactness. Its capped minima converge
to that minimum by~\eqref{eq:state-cut} starting at $t+1$, preserving
the tested split. Thus the test eventually succeeds as the upper
bounds decrease to $V$. Searching short intervals in parallel gives
arbitrary precision at any row shared by all optima. This supplies
no general stabilization bound for the selected digits.

\subsection{An exact criterion for computing the selected digits}

The convergence in Proposition~\ref{prop:joint-selection} is a statement
about limits. We next identify the separation needed for a finite
test. For a string $a$ write $J_a$ and $A_H(a)$ for the minimum full
and capped costs among encodings beginning with $a$. Both minima
exist by compactness. The constraints on a history $u$ of index $i$
are $L_iq_u\le q_{u+}\le H_iq_u$ with the endpoints defined in
Section~\ref{sec:attain}. At a null history every prescribed digit
is feasible. For a positive integer $k$, let $d$ be the largest
child depth $|u|+1$ of a history represented among the first $k$
digits. Define
\[
 g_k=\min\bigl(\{1\}\cup
    \{J_a-V: |a|=k,\ a<\omega^*_{1:k}\}\bigr),
\]
where the order is lexicographic. Finiteness and attainment give
$g_k>0$ for each $k$.

\begin{theorem}[Effective selection criterion]\label{thm:criterion}
The digits of $\omega^*$ are uniformly computable if and only if
there is a total computable map $\gamma:\mathbb N_{>0}\to\mathbb Q_{>0}$ with
$0<\gamma(k)\le g_k$. Given such a bound at depth $k$, take an
integer
\[
 H>\frac{30+6(d+6)}{\gamma(k)} .
\]
Starting with the empty string $a$, append zero when
$A_H(a0)\le A_H+30/H$ and one otherwise. After $k$ tests the
result is exactly $\omega^*_{1:k}$.
\end{theorem}
\begin{proof}
The face calculation above evaluates each constrained cap exactly.
For $H>d$, \eqref{eq:state-cut} applied at $d$ gives
\[
 0\le J_a-A_H(a)\le (d+5)(d+6)/(H-d).
\]
Indeed an optimal capped law fixes a feasible marginal at $d$, which
the continuation preserves. Thus all the $J_a$ are uniformly
computable. If the selected prefix is known, approximate $V$ and the
finitely many earlier costs until each difference has a positive
rational lower bound. Their minimum with one provides $\gamma(k)$.

Conversely, \eqref{eq:average-cut} for a capped minimizer gives
$V\le(1+5/H)A_H\le A_H+30/H$. Every prefix of $\omega^*$ passes
the cost test. To exclude an earlier string $a$ of length $k$, put $r=V+\gamma(k)\le7$.
For any completion of that string and $d\le j<H$, follow the first
$j$ steps, retrace on failure and repeat with fresh private reflections.
The first trial preserves the digit restrictions. Each player can
preselect all trials, and when a trial fails both return home.
Its repeated mean is $(a_j+j s_j)/(1-s_j)$, so
$r\le a_j+(j+r)s_j$. The inequality holds also when $s_j=1$.
Substituting $s_j=a_{j+1}-a_j$ and telescoping yields
\[
 A_H(a)\ge r-\frac{(d-1+r)(r-1)}{H-1+r}
          \ge r-\frac{6(d+6)}{H},
\]
since $a_d\ge1$. This exceeds $A_H+30/H$.
Every shorter prefix preceding the selected prefix has only such
length-$k$ extensions and therefore also fails.
Each prefix box is the union of its two closed children, including
both encodings of their common endpoint. The algorithm therefore
finds the first passing string, as claimed.
\end{proof}

Digit $j\ge1$ of row $i\ge0$ occurs at
$k=(i+j-1)(i+j)/2+i+1$. Determining this prefix specifies the
probability to within $2^{-j-1}$ by the midpoint of its binary interval.
The equivalence concerns the chosen digit representation. It does
not assert a positive computable separation rate for this game or
require the same criterion for every possible optimal law.

\subsection{Private decisions against an optimal law}

Write $K(P,N)$ for the four-orientation mean with independent word
laws $P,N$, and $K_H$ for its capped version. A word denotes a point
mass in either argument. Against an optimal $\mu$, let $\sigma_j(u)$ be
the survival probability through time $j$ of a prescribed length-$j$
prefix $u$, with $\sigma_0=1$. Write $w\succeq u$ when $w$ extends $u$.
For an infinite extension $w$ write
$w_{1:j}$ for its first $j$ signs. The private continuation satisfies
\[
 L_t(u)=\min_{w\succeq u}\sum_{j\ge t}\sigma_j(w_{1:j})
       =\sigma_t(u)+\min\{L_{t+1}(u+),L_{t+1}(u-)\}.
\]
Compactness and lower semicontinuity give the minimum, possibly
infinite. The second equality partitions extensions by their next sign.

\begin{theorem}[Private optimality and mixing]\label{thm:private-mixing}
Every word $w$ has $K(w,\mu)\ge V$, with equality on the support of
$\mu$. At every occupied $u$,
$L_t(u)=V-\sum_{j<t}\sigma_j(u_{1:j})$, and each occupied child minimizes
the private recursion.

Suppose both children are occupied. Write $m=\mu[u]$, $p=\mu[u+]/m$
and let $P,N$ be their respective conditional laws. Set
$A=K(P,P)$, $B=K(N,N)$, $C=K(P,N)$ and $\Delta=A+B-2C$.
Let $E_P,E_N$ be the respective means against the conditional law
outside $[u]$, taken as zero if $m=1$. Changing just this row to $y$
in both copies gives
\[
 J(y)-V=m^2\Delta(y-p)^2,\qquad \Delta\ge0.
\]
For $\pi_*$ every such split has $\Delta>0$, and then
\[
 p=\frac{m(B-C)+(1-m)(E_N-E_P)}{m\Delta}.
\]
\end{theorem}
\begin{proof}
A word can have infinite self-cost. Test the common law
$(\mu+z\delta_w)/(1+z)$ at cap $H$ for every $z\ge0$. Bounding its
diagonal term by $H$ gives
\[
 0\le a_H(\mu)-A_H+2z(K_H(w,\mu)-A_H)+z^2(H-A_H).
\]
Thus $K_H(w,\mu)\ge A_H-\sqrt{(V-A_H)(H-A_H)}$. The right side
tends to $V$ by Theorem~\ref{thm:uniform}, giving $K(w,\mu)\ge V$.
Averaging gives equality almost surely.
Lower semicontinuity extends equality to the support. The cost before
$t$ is fixed on $[u]$, proving both private assertions.

All entries used in the expansion are finite by positive mass. The common mean
is quadratic in $y$ with leading coefficient $m^2\Delta$ and derivative
zero at its interior minimum $p$. Expansion gives both formulas. If
$\Delta=0$, replacing the row by zero preserves optimality and strictly
lowers the code, impossible for $\pi_*$.
\end{proof}

\paragraph{Simultaneous changes of mass.}
A possibly different optimum has strict curvature on every finite
partition. Among optimal laws choose one maximizing the continuous
functional $R(\mu)=\sum_{j\ge1}2^{-j}\sum_{|u|=j}\mu[u]^2$.
It is strictly convex since cylinders distinguish laws. For any
finite partition into positive-mass cells let $v$ be the mass vector
and $G$ the matrix of means between conditional laws. Then
$Gv=V\one$ by Theorem~\ref{thm:private-mixing}. For $z\ne0$ with
$\one^\top z=0$, small changes $v\pm\epsilon z$ give
$z^\top Gz\ge0$. Equality would give two distinct optima averaging
to the chosen law, contrary to maximality of $R$. Decomposition along
$v$ now gives $G\succ0$ and $v=VG^{-1}\one$. Both this identity and
the mixing formula hold with the conditional laws fixed. Neither
implies uniqueness under joint changes of the continuations.
\begin{corollary}[Decisions in every occupied subtree]\label{cor:branching}
In each occupied cylinder there are arbitrarily long occupied
histories at which the next action is deterministic and arbitrarily
long ones at which it is genuinely randomized.
\end{corollary}
\begin{proof}
For two canonical walks, the four contact times are the first visits
to $1$ and $-1$ by each of $(X+Y)/2$ and $(X-Y)/2$. Exactly one
coordinate moves at each step. To visit both signs, one coordinate
needs at least three of its own moves. Thus the four times in
increasing order are at least $1,2,4,6$, with mean at least $13/4$.

Suppose an occupied history of length $h$ and mass $m$ has an
occupied extension by $j$ consecutive plus signs. Against any word
in the original cylinder both parallel orders survive through $h$,
and at least one survives through $h+j$, since the extension moves
at maximal speed in one direction. The other two times have sum at
least four. By Theorem~\ref{thm:private-mixing}, averaging the cost
of the extension against the entire population gives
\[
 V\ge(1-m)\frac{13}{4}+m\frac{2h+j+6}{4}.
\]
This bounds $j$ for each fixed occupied history. Starting in the given
cylinder, follow plus whenever it has positive conditional probability,
and minus otherwise. The resulting infinite word must encounter
infinitely many forced minus decisions, since a final such decision
would be followed by an unbounded plus run. It must also encounter
infinitely many genuine splits. Otherwise the last split would leave
a single word of positive mass. Two equal draws of that word with
parallel orientations never meet, contradicting finite mean.
\end{proof}

\section{Computing the integer coefficients}\label{sec:coefficients}

\subsection{A spectral formula}
In this section $N=n=h^2+1$ and $d=d_h$.

A histogram records the number of occurrences of each word in a
table. The binary length of $I_h$ can be computed without visiting
all full histograms. Index the $m=2^{h-2}$ canonical
words and put $K_{ij}=\sum_{s,r}\tau_{ij}^{sr}$, $G_{ij}=4h-K_{ij}$.
Interchanging $i,j$ permutes the signs by $(s,r)\mapsto(-r,-s)$,
so $G$ is symmetric. For a vector $x$ of nonnegative integer counts let $|x|=\sum_i x_i$.
Write $\binom{t}{x}=t!/\prod_i x_i!$ when $|x|=t$, and put
\[
 E(x)=\sum_i\binom{x_i}2G_{ii}+\sum_{i<j}x_ix_jG_{ij},\qquad
 C_t=\{x:|x|=t\},\quad W_t(x)=\binom{t}{x}2^{E(x)} .
\]
On $C_s\times C_t$ set $Q_{st}(x,y)=2^{x^\top G y}$ and let
$D_t=\diag(W_t)$. Set $a=\lfloor(N+1)/3\rfloor$, $b=N-2a$.

\begin{theorem}[Three-group trace]
\label{exch:walk-trace}
Let $A=D_a^{1/2}Q_{aa}D_a^{1/2}$ and $B=D_a^{1/2}Q_{ab}D_b^{1/2}$.
Let $\Pi_\lambda$ be the orthogonal projector onto the
$\lambda$-eigenspace of $A$, and $\|\cdot\|_F$ the Frobenius norm. Then
\[
 I_h=\operatorname{tr}(D_aQ_{aa}D_aQ_{ab}D_bQ_{ba})
     =\sum_\lambda\lambda\|\Pi_\lambda B\|_F^2,\qquad
 \ell_h=h-\frac{\lfloor\log_2 I_h\rfloor}{d}.
\]
As $h\to\infty$, measuring size by the number
$H=\binom{m+N-1}N$ of full histograms, the integer trace costs at most
$H^{(\log_2 7)/3+o(1)}$ bit operations. The same bound holds
for the finite table selection in Theorem~\ref{thm:main}.
\end{theorem}
\begin{proof}
Fix three disjoint groups of labels of sizes $a,a,b$.
Expanding the trace charges the three internal gains and the three
cross gains exactly once. The multinomials count all assignments
within each fixed group. Equal words in different groups still earn
their pair gain. By cyclicity the trace equals
$\operatorname{tr}(A B B^\top)$, proving the spectral identity.

This is a weighted triangle computation, related to the grouping
method for subgraphs~\cite{NesetrilPoljak1985}. Multiply the first
two matrices $D_aQ_{aa},D_aQ_{ab}$ and take an entrywise inner
product with $(D_bQ_{ba})^\top$. Pad to the next power of two
above or equal to $M=|C_{\lceil N/3\rceil}|$. Strassen's
recurrence~\cite{Strassen1969} takes seven half-size products
and $O(M^2)$ additions. An occupied list has at most $N$ indices
of $h-2$ bits. Each matrix entry therefore costs polynomial time
in $h$ to construct and has $O(hN^2+N\log N)$ bits. Each descent
or recombination level adds only a constant to the bit length,
apart from the single scalar product at each leaf. Thus the bit
cost is $\operatorname{poly}(h)M^{\log_2 7}$.
Since $m^t/t!\le |C_t|\le m^t$, this gives the claimed exponent.

For label-specific allowed sets $U_j$, replace each group's
multinomial by the coefficient of $X^x$ in
$\prod_{j\text{ in group}}\sum_{i\in U_j}X_i$.
Multiplying the linear forms successively uses at most $M$ states
per layer and $m\le M$ successors per state. The three diagonals
may now differ. The integer trace still applies, and the $2q$
conditional evaluations cost only a polynomial factor more.
\end{proof}

The exponent is approximately $0.935785$. The matrices still grow
exponentially. A spectral truncation omitting eigenvalues of modulus
at most $\rho$ has error at most $\rho$ times the omitted squared
projection mass. Negative eigenvalues matter. At $h=3$ the two
pure histograms give a principal minor of $Q_{aa}$ equal to
$2^{4a^2}-2^{6a^2}<0$.

\subsection{Elimination at fixed total}
Process types in order, reserving type $m$ as reference.
For $r$ labels left and previous counts $x_p$, keep only
$f_j=\sum_{p<i}x_p(G_{pj}-G_{pm})$ for $j\ge i$.
Start with weight one at $(N,0)$. For each $0\le k\le r$ assigned to $i$,
put $s=r-k$ and add the current weight times
\[
 \binom rk 2^{kf_i+\binom k2 G_{ii}+ksG_{im}}
 \quad\text{to}\quad
 \big(s,(f_j+k(G_{ij}-G_{im}))_{j>i}\big).
\]
Force $k=r$ at the last type and sum completed branches once.
Indeed the running exponent counts all internal gains plus
$r\sum_{p<i}x_pG_{pm}$. Its change is exactly the displayed
exponent, so merged states have identical future updates.

\subsection{Nonrationality of the generating function}

\begin{proposition}[Obstruction to a scalar recurrence]
\label{exch:walk-obstruction}
The ordinary generating function $\sum_{h\ge2}\ell_h z^h$ is
not rational. In particular, the full sequence obeys no eventual
fixed-order linear recurrence with constant coefficients.
\end{proposition}
\begin{proof}
On the unit grid two independent identically distributed physical $h$-step words coincide
with probability at least $2^{-h}$ by Cauchy--Schwarz. Then the
players remain two units apart. Thus $\E T\ge a_h(\mu)+2^{-h}$, and
the grid reduction gives $V\ge\ell_h+2^{-h}$.

Rationality would give a rational generating function $F$ for
the differences $\ell_{h+1}-\ell_h\to0$. It is analytic in the
unit disk. For $|\zeta|=1$, splitting off a finite initial sum
and bounding the tail by its coefficient supremum yields
$(1-r)F(r\zeta)\to0$ as $r\uparrow1$. This excludes poles on
the circle. Cauchy's estimate on a larger circle forces exponential
decay. Yet $d_h=2h^2(h^2+1)$ clears the denominator of $\ell_h$,
so a nonzero difference has modulus at least $1/(d_hd_{h+1})$.
The sequence would eventually equal its limit, contradicting
strictness. This argument concerns the full sequence. It does not decide rationality
of the function $\mathcal D$ or of the number $V$.
\end{proof}

\section{An integral formula for the value}\label{sec:integral}

The final integral for $V$ uses none of the indices $b_h$. Its integrand
uses finite tables of variable size. The integration variable is
an analytic device and is never a common random signal in the game.

\subsection{A distribution over finite trials}
For a uniform $u\in(0,1)$ read the numbers $J,G_1,G_2$ of zeros
preceding the first three ones successively in its binary expansion.
Set $N=1+G_1+G_2$ and read the next $NJ$ bits as $N$ rows of
$J$ signs in row order. Zero denotes minus. Ignore the null set
of ambiguous or incomplete expansions. With $X_i(l)$ the displacement
of row $i$ through $l$, put
\[
 C(u)=\frac1{4N^2}\sum_{i,j=1}^N\sum_{a,b=\pm1}
 \min\big(\{1\le l\le J:aX_i(l)-bX_j(l)=2\}\cup\{2J+6\}\big).
\]
For each fixed table this is the legal mean $a_J(\mu)+(J+6)s_J(\mu)$.
Here $\mu$ is the empirical law of this table with fair reflections.
The players draw labels with replacement, privately reflect,
retrace on survival and switch to the mean-six fallback.

For $J=0$ the fallback starts immediately.
With natural logarithms define
\[
 Z(t)=\int_0^1 e^{-tC(u)}\,du,\qquad
 f(t)=-t^{-1}\log Z(t),\qquad
 H(t)=-\log Z(t)+tZ'(t)/Z(t).
\]
Thus $H(t)$ is the relative entropy of density $e^{-tC}/Z(t)$
against uniform measure and $f'=-H/t^2$.

\subsection{Dilation and evaluation at one}
\begin{theorem}[Scalar dilation and quadrature]
\label{exch:dyadic-integral}
For $t>0$ and $z$ near zero, use $0^0=1$ and $h=2^k$ in the summand. Define
\[
\begin{aligned}
 W(z,t)&=\int_1^\infty z^{\lfloor\log_{32}v\rfloor}
               \frac{H(tv)}{tv^2}\,dv,\\
 A(z)&=\frac{z}{4(2-z)}+f(32)-2-zW(z,32),\\
 \Psi(z)&=\sum_{k\ge1}z^{k-1}
   \left[(1+h^{-2})\left(f(h^5)-h-\frac1{2h}\right)
                  +\frac{b_h}{2h^4}\right].
\end{aligned}
\]
With $D(z)=\mathcal D(z)$ from Corollary~\ref{cor:pole}, the unique solution analytic at zero of
\[
 D(z)=A(z)+(z-1)\Psi(z)-\frac{z-1}{z-4}\big[D(z/4)-A(z/4)\big]
\]
is the dyadic series. Its value at one is
\[
 \boxed{\displaystyle
 D(1)=\frac{13\sqrt2}{2}+\frac{5\sqrt3}{3}-\frac{29}{4}
       -8\int_0^1 \frac{(1-x)^7}{x^9}
           H\!\left(\left(\frac{x}{1-x}\right)^8\right)\,dx .}
\]
The outer integrand extends continuously by zero at both ends.
In particular $V=7/4+D(1)$.
\end{theorem}
\begin{proof}
Here $J$ and $N$ are independent. Their respective masses at
integers $j\ge0$ and $n\ge1$ are $2^{-j-1}$ and $n2^{-n-1}$.
For a given $N=n$ there are $n$ possible pairs of zero counts
with sum $n-1$. The bound $V\le C\le2J+6$ permits differentiation
and gives the continuous extension
$f(0)=\E C$. Sample $n=h^2+1$ independent rows from an optimal law.
The expected empirical capped mean at $h$ is at most $V+h/n$ by restoring
the diagonal. Averaging the retrace cuts as in
\eqref{eq:average-cut} gives a fixed table and cut $j<h$
with cost at most $(1+5/h)(V+h/n)\le V+34/h$.
The corresponding binary event has probability
$n2^{-(j+n+2+nj)}\ge2^{-(h^3+2h+1)}$. Hence for $t\ge1$, taking
$h=\max(2,\lceil t^{1/4}\rceil)$ gives
\[
 0\le f(t)-V\le34/h+(h^3+2h+1)(\log 2)/t\le44t^{-1/4}.
\]
Each interval $[32^j,32^{j+1}]$ in $W$ contributes
$z^j[f(32^jt)-f(32^{j+1}t)]$, so $W$ is analytic for
$|z|<2^{5/4}$. Put $u_h=f(h^5)-\ell_h-1/(2h)$.
Since $5/4>\beta$, Corollary~\ref{cor:pole} gives
$u_h=O(h^{-\beta})$. For $U(z)=\sum_{k\ge1}u_{2^k}z^{k-1}$,
the identity $d_h=2h^4(1+h^{-2})$ gives
$\Psi(z)=U(z)+U(z/4)/4$. Taking successive differences gives
$D(z)-A(z)=(z-1)U(z)$, using $u_2=f(32)-2$.
Eliminate $U$ to obtain the equation. A first nonzero coefficient
of degree $j$ in a difference of solutions would equal
$-4^{-j-1}$ times itself. This proves uniqueness.

At one the two terms involving $\Psi$ and the smaller argument
vanish. Thus $D(1)=f(0)-7/4-\int_0^\infty H(t)t^{-2}\,dt$.
To compute $f(0)$, the labels coincide with probability
$\E(1/N)=1/2$. Distinct labels give a half-gap walk with
holding probability $1/2$ and step probabilities $1/4$ each. With equal labels the half-gap is
frozen or follows a simple walk, each with probability $1/2$.
Before cutting, the resulting first-passage generating function is
\[
 P(y)=\frac{1-\sqrt{1-y}}{2(1+\sqrt{1-y})}
       +\frac{1-\sqrt{1-y^2}}{4y}.
\]
Indeed, on a first step away from the target the return and
the remaining descent have independent copies of the original
passage law. Thus the two passage transforms solve $r=y(1+r)^2/4$ and
$r=y(1+r^2)/2$, taking the roots vanishing at zero.
Summing the cut cost with survival series $(1-P(y))/(1-y)$ gives
\[
 f(0)=8(1-P(1/2))-\tfrac12P'(1/2)
      =13\sqrt2/2+5\sqrt3/3-11/2.
\]
Finally $H'(t)=t\operatorname{Var}_t(C)$ in the tilted law, so
$H(t)=O(t^2)$ at zero. At infinity
$H(t)\le t(f(t)-V)=O(t^{3/4})$. The substitution
$t=(x/(1-x))^8$ gives the displayed integral and the endpoint
claims.
\end{proof}

The integral for $V$ can also be used without the dilation equation.
Since $f'=-H/t^2$ and $f(t)\to V$, integration recovers
$V=f(0)-\int_0^\infty H(t)t^{-2}\,dt$ directly.
The contribution beyond $t=M\ge1$ is at most $44M^{-1/4}$.
This characterization does not supply an elementary closed form.

\section{Arithmetic for the comparison at nine}\label{app:nine-arithmetic}

This appendix proves \eqref{eq:nine-comparison} for
Theorem~\ref{thm:compass-nine}. All entries below are rational.
We give the row calculations so that neither the optimizer nor
the numerical supplement is needed.

\paragraph{Prefix classes.}
In addition to the singleton words $I\cup C\cup\{t\}$, use the
following inclusive ranges. The first word labels each class.
\[
\begin{array}{rrrrrrr}
0\text{--}31 &32\text{--}47 &48\text{--}55 &56\text{--}59 &60 &64\text{--}79 &80\text{--}87\\
88\text{--}89 &90 &96\text{--}99 &100\text{--}101 &104 &109 &110\text{--}111\\
115 &116\text{--}119 &120\text{--}121 &122\text{--}123 &124\text{--}127 &&
\end{array}
\]
Write $b_i^-(k),b_i^+(k)$ for the counts of ones through position
$k$ in the first and last words of class $i$. The following rules
give the block minima. Missing times are $9$.
\begin{itemize}
\item $O_{ij}$ is one plus the first $k$ with
$b_i^+(k)+b_j^+(k)>k$.
\item For $i\ne j$ take the first $k$ with $b_i^+(k)>b_j^-(k)$,
then the first $l>k$ with
\[
 b_j^+(l)-b_j^+(k)-b_i^-(l)+b_i^-(k)\ge2 .
\]
Use $18$ if $k$ is missing. Otherwise use $k+l$. The smaller
of this result and the result with $i,j$ exchanged is $P_{ij}$.
\end{itemize}
Indeed, each class has a fixed prefix followed by free bits.
To reach the first difference $+1$ as early as possible, maximize
the first count and minimize the second. Then reverse these choices
for the remaining free bits. If a later first hit were used, either
both paths were still prescribed at the earliest hit, or a free
path could copy the other until the later hit. Thus delaying that
hit cannot advance the second one. Taking both orders accounts for
either sign being reached first.

For classes of size $1,2,4,8,16,32$, respectively, use
\[
 P_{ii}=18,\quad 35/2,\quad 67/4,\quad 79/5,\quad 29/2,\quad 13 .
\]
To justify the diagonal, condition both draws on the same class
and sign. With a common prefix of length $j$ their cost coefficient
is at least $2j+2D_{9-j}$. For $j=3$ use
Theorem~\ref{thm:compass-six}. For the remaining nonsingletons
let $H_h,L_h$ be the sum and difference of the same-sign and
opposite-sign matrices $2K_h$ on all canonical words at cap $h$.
The leading minors in binary order and the last column below give
the bounds by completing squares, as
$2D_h\ge(2\one^\top H_h^{-1}\one)^{-1}$.
\[
\begin{array}{c|l|l|c}
 h&H_h&L_h&(2\one^\top H_h^{-1}\one)^{-1}\\\midrule
 2&7&1&7/2\\
 3&10,19&2,3&19/4\\
 4&13,25,83,58&3,5,13,34&29/5\\
 5&16,31,104,177,778,1028,804,736&4,7,20,33,106,140,656,464&46/7
\end{array}
\]
Here the square completion minimizes over the affine mass
constraint. The relaxation is intentional. At $h=5$ the
smallest entry of $H_5^{-1}\one$ is $-1/46$, so the last
column need only give a lower bound.

For convenience the upper triangle below, including the diagonal,
is that of $H$. The strict lower triangle is that of $L$, whose
first six diagonal entries are $12$ and last six are $14$.
\begingroup\small\setlength{\arraycolsep}{3.7pt}\setcounter{MaxMatrixCols}{12}
\[
\begin{pmatrix}
24&22&22&14&16&17&14&14&14&14&13&13\\
10&24&23&14&15&15&14&14&14&14&13&13\\
10&11&24&14&15&15&14&14&14&14&13&13\\
2&2&2&24&20&21&16&16&16&17&15&15\\
4&3&3&8&24&23&15&15&15&15&14&14\\
5&3&3&9&11&24&15&15&15&15&14&14\\
0&0&0&0&1&1&22&21&16&18&15&15\\
0&0&0&0&1&1&13&22&16&17&15&15\\
2&2&2&4&3&3&8&8&22&20&16&17\\
2&2&2&5&3&3&10&9&12&22&15&15\\
3&3&3&5&4&4&7&7&8&7&22&21\\
3&3&3&5&4&4&7&7&9&7&13&22
\end{pmatrix}
\]
\endgroup
The columns at $t$ before the two corrections are
\begin{align*}
 M_{It}^\top&=(16,15,15,17,18,17,18,17,19,19,14,14),\\
 N_{It}^\top&=(4,3,3,5,6,5,10,9,11,11,6,6).
\end{align*}
The leading minors of $H,L$ are
\begin{align*}
 H\colon\ &24,92,160,2468,15016,14420,138396,262372,\\
 &2144868,4561571,38534990,53034420,\\
 L\colon\ &12,44,76,884,5272,5012,68732,132452,\\
 &979468,1387947,7211966,7325076 .
\end{align*}
The elimination rule in Theorem~\ref{thm:compass-six} applies
to all these lists.

\paragraph{The common rows.}
The two arrays below give the integer numerators of
$(u_i,r_i)$ and $(v_i,s_i)$ for $i\in E$, each with denominator
$1000$. The first twelve columns after the index follow the order
of $I$. The last two columns give the auxiliary coordinates.
\begingroup
\small\setlength{\tabcolsep}{2.9pt}\renewcommand{\arraystretch}{1.06}
\begin{center}
\begin{tabular}{r|*{12}{r}|rr}
\toprule
$i$&\multicolumn{12}{c|}{$1000u_i^\top$}
 &\multicolumn{2}{c}{$1000r_i^\top$}\\\midrule
0&472&13&13&-46&-5&22&-60&221&28&19&804&-481&470&1322\\
32&54&232&215&5&-1&-28&-565&771&222&-62&-2&159&-32&-550\\
48&-27&365&378&-4&-50&59&209&70&13&103&-1115&999&44&717\\
56&629&137&139&682&-408&-218&-141&145&-50&47&-6&44&162&-582\\
60&924&30&30&-1&810&-784&-3&-1&-3&0&-3&1&-205&-552\\
64&-540&181&192&288&455&-231&83&-22&-217&346&453&12&22&262\\
80&-781&221&339&-69&-799&1493&-47&352&317&139&658&-823&-206&-80\\
88&-486&101&253&237&493&84&-1&189&184&-194&-112&252&-199&751\\
90&-2&-8&-8&793&390&-208&-62&76&-4&11&8&14&-107&265\\
96&364&-98&-98&-68&725&-484&-301&449&-160&365&-129&435&-206&514\\
100&88&-20&-20&250&-250&4&615&209&443&-407&-135&223&1157&-106\\
104&-9&8&10&1&1&6&-3&2&819&44&471&-350&-7&-5\\
109&342&-126&-128&-347&23&425&84&292&615&38&93&-311&418&546\\
110&-259&702&-298&-278&15&444&-357&704&872&-284&203&-464&11&524\\
115&20&-8&-5&94&-82&-4&-797&806&-886&902&40&920&-175&252\\
116&213&-54&-53&190&369&-460&829&-704&100&-39&356&253&-6&922\\
120&-8&5&4&-557&83&474&141&-4&-172&448&207&379&-205&-1597\\
122&55&-33&-1&-557&-355&943&220&-21&-68&277&225&315&-142&-661\\
124&-9&143&4&122&633&-569&66&160&84&-77&41&402&34&-1535\\
\bottomrule
\end{tabular}

\medskip
\begin{tabular}{r|*{12}{r}|rr}
\toprule
$i$&\multicolumn{12}{c|}{$1000v_i^\top$}
 &\multicolumn{2}{c}{$1000s_i^\top$}\\\midrule
0&363&-17&-20&-35&45&54&33&-135&-48&118&-802&860&-230&-1600\\
32&476&6&2&23&47&6&-528&791&314&-427&-85&-23&754&1225\\
48&104&211&206&-327&153&-10&-265&55&54&29&1294&-889&-698&-218\\
56&547&152&153&547&-453&-92&-75&-106&-61&206&15&76&455&263\\
60&1125&-30&-31&282&1003&-1173&243&-63&185&-305&33&-153&517&-225\\
64&-272&3&-8&-142&655&6&1210&-1107&-5&19&-321&341&-18&1276\\
80&-138&34&-36&250&510&2&-46&592&-90&-329&538&-458&380&-821\\
88&69&-12&-164&561&182&125&-467&23&299&89&224&-28&-414&-295\\
90&-4&-14&-14&781&396&-213&-13&-63&-11&74&15&27&-208&100\\
96&-167&48&47&262&-494&97&914&93&536&-427&38&-28&134&-20\\
100&-149&-13&-12&-608&453&-93&17&388&-27&372&-409&817&-590&336\\
104&1&-6&-5&-13&0&6&5&2&813&55&470&-342&-3&-7\\
109&497&-138&-133&-42&79&233&104&370&551&103&3&-340&-601&-505\\
110&-103&689&-309&1&97&229&-423&881&684&-40&54&-425&-524&-281\\
115&250&-69&-64&446&90&-407&-458&735&-636&486&79&717&-106&843\\
116&630&-111&-109&992&546&-1045&1741&-867&777&-1114&460&-321&-1062&-350\\
120&123&-1&-2&-348&215&268&188&-65&-82&339&214&298&1851&25\\
122&-47&-16&326&-214&107&414&389&-36&107&-21&26&341&1014&-483\\
124&482&10&-136&162&146&79&406&86&17&-5&124&139&74&1051\\
\bottomrule
\end{tabular}
\end{center}
\endgroup

\paragraph{Entrywise comparison.}
First take $i,j\in I\cup C\cup\{t\}$. Form
$P'=(\mathcal A+\mathcal B)/2$, $O'=(\mathcal A-\mathcal B)/2$.
Substitution gives the following nonzero decreases, up to symmetry.
\[
\begin{array}{c|l|c}
 & (i,j)&\text{decrease}\\\midrule
 P-P'&(61,94),(61,95),(105,114)&2\\
 &(62,95),(91,107),(102,107)&1\\
 &(91,108)&p\\
 \midrule
 O-O'&(93,108),(94,108),(95,108)&o\\
 &(108,108)&\ell
\end{array}
\]
All are nonnegative. This proves \eqref{eq:nine-comparison}
for these pairs.

For $i\in E$ evaluate the slack
$h_{ij}=M_{ij}-\mathcal A_{ij}-|N_{ij}-\mathcal B_{ij}|$.
Only the column $t$ depends on the choice of comparison.
For $j\ne t$ the two entries to subtract are given by
\begin{align*}
 \mathcal A_{ij}
   &=u_i^\top H u_j+\gamma r_{i1}r_{j1}+r_{i2}r_{j2}
        +(1+\mathbf1_{\{j\in E\}})/200,\\
 \mathcal B_{ij}
   &=v_i^\top L v_j+s_i^\top s_j .
\end{align*}
For $j=t$ use
\[
 \mathcal A_{it}=u_i^\top f+\gamma\xi r_{i1}+1/200,\qquad
 \mathcal B_{it}=v_i^\top g+\delta(1-\one^\top v_i)+\zeta s_{i2}.
\]
The following short arithmetic check keeps the products small.
In these four formulas only, substitute the exact terminating decimals
\[
 \gamma'=0.502,\qquad p_*'=1.7306,\qquad o_*'=0.2718,\qquad
 \delta_0'=2.8884 .
\]
The four absolute errors are less than $3,2,1,2$ times $10^{-5}$,
respectively. These bounds follow by multiplication, using
$\delta_0=2420975/838176$ and
\[
 \gamma=\frac{46453284624206500842224608}{92541657028123631245769445}.
\]
Each entry of $u_i,v_i$ has modulus below $2$,
$|r_{i1}|<6/5$ and $0\le\one^\top v_i\le2$.
Hence the slack changes by less than $2\cdot10^{-4}$.
For example, the change in column $t$ is bounded above by
$(4\cdot2+4\cdot1+(6/5)\cdot3+2)10^{-5}$.

Write $h'_{ij}$ for the resulting rational slack. In each row
the four columns below give $\lfloor10^4\min_j h'_{ij}\rfloor$
on $I\cup C$, on $E$, and on the single column $t$ for $*$ and
$0$, respectively. For example, at $(48,88)$ the prefix rule
gives $P_{ij}=O_{ij}=9$, and the two row products give
$h'_{ij}=3629/7812500$. Its entry in the second column is $4$.
\begin{center}
\small
\begin{tabular}{r|rrrr@{\qquad\qquad}r|rrrr}
\toprule
$i$&$I\cup C$&$E$&$t_*$&$t_0$&
$i$&$I\cup C$&$E$&$t_*$&$t_0$\\\midrule
0&20&20&1636&64&100&40&16&1568&2359\\
32&30&15&9419&16116&104&30&25&120&394\\
48&90&4&3532&1857&109&10&12&3491&1118\\
56&30&10&100&827&110&30&13&6385&450\\
60&20&12&162&399&115&10&10&5799&648\\
64&30&20&14192&34&116&20&12&1035&4626\\
80&30&18&10939&98&120&10&9&127&1996\\
88&40&4&119&6791&122&40&31&1017&6418\\
90&20&12&90&522&124&50&22&192&164\\
96&30&13&1621&6844&&&&&\\
\bottomrule
\end{tabular}
\end{center}
The smallest entry is $4$, so each unrounded slack is strictly
positive. This completes the comparison for all classes.

\clearpage
\section{Two ordinary optima and their prefixes}\label{app:fair-arithmetic}

\paragraph{Computer-assisted inputs.}
The ordinary comparison in \texttt{anc/finite-clock/fractional.md}
gives two minimizers $p,q$ on $44$ and $47$ positive-first words at
a common cap $s$, where
\[
 |s-(11+c)|<10^{-22},\qquad c=0.947278000525965081274179144733.
\]
Each law is within $10^{-13}$ in $\ell^1$ of the corresponding rational
vector in \texttt{fractional/design.json}, in the same order and on
the same support. The ordinary endpoint comparison in
\texttt{integer.md} gives $A_{12}>4.17852$. For the recorded vectors
the two ordinary costs at twelve are respectively below $4.1785262$
and $4.1785529$. Since $0\le K_{12}\le12$, moving either vector
by $\delta$ in $\ell^1$ changes its cost by at most $24\delta$.
Thus the mean cost at twelve is below $4.17854$, giving
$L<1/50000$ in Theorem~\ref{thm:fair-clock}.

\paragraph{Where the saving comes from.}
Encode a positive step by $0$ and a negative step by $1$.
Write $[w]$ for the set of words beginning with $w$. The supports
are covered by four disjoint classes $U,W,D,J$. We distinguish a
subclass $V$ of $U$.
\[
 \begin{aligned}
 U&=[001111]\cup[010111]\cup V,\qquad V=[0101101],\\
 W&=[0110011],\qquad D=[01101],\qquad J=[0111].
 \end{aligned}
\]
For $d=q-p$ put $(u,v,w,e)=(d(U),d(V),d(W),-d(J))$.
Summing the recorded prefix masses, allowing $2\cdot10^{-13}$
error in each difference, gives
\[
 18<10^4u<19,\qquad 10^4v>10,\qquad 10^4w>25,\qquad 10^4e>37 .
\]

For opposite starts one initial order meets at step one. The other
meets when the two words together have more than $k$ ones in their
first $k$ bits. This first happens between steps three and seven.
The prefixes above give the following count. Each condition includes
both orders of the pair.
\[
\begin{array}{cll}
\toprule
 k&\text{Pairs still waiting after step }k&
 \text{Mass under }d\otimes d\\
\midrule
 3&\text{At least one word in }U&-u^2\\
 4&\text{At least one in }U,\ \text{neither in }J&2ue-u^2\\
 5&\text{One in }U,\ \text{the other in }W&2uw\\
 6&\text{One in }V,\ \text{the other in }W&2vw\\
\bottomrule
\end{array}
\]
For instance the second row has mass $e^2-(e-u)^2$, since $d$ has
total mass zero. The constant part of the two meeting times also
cancels. Summing the last column and averaging over initial orders
gives, for every $t\in[s,12]$,
\[
 10^8 O_t[d]=10^8\{u(w+e-u)+vw\}
 >18(25+37-19)+10\cdot25=1024>1000 .
\]
Hence $g>1/400000$. The ordinary minima are certified by
\texttt{anc/finite-clock/verify.py}. The prefix masses and the
two costs at twelve are checked by \texttt{anc/check\_fair.py}.

\begingroup\small\raggedright
\setlength{\bibsep}{5pt plus 1pt minus 1pt}
\bibliographystyle{plainnat}
\bibliography{references}

@article{Alpern1995,
  author = {Alpern, Steve},
  title = {The Rendezvous Search Problem},
  journal = {SIAM Journal on Control and Optimization},
  volume = {33}, number = {3}, pages = {673--683}, year = {1995},
  doi = {10.1137/S0363012993249195}
}

@article{Alpern2007,
  author = {Alpern, Steve},
  title = {Rendezvous Search with Revealed Information: Applications to the Line},
  journal = {Journal of Applied Probability},
  volume = {44}, number = {1}, pages = {1--15}, year = {2007},
  doi = {10.1239/jap/1175267160}
}

@article{BraunWierman2019,
  author = {Braun, Jeff and Wierman, John C.},
  title = {Bayesian Framework for the Rendezvous Problem on the Line},
  journal = {Congressus Numerantium},
  volume = {234}, pages = {247--260}, year = {2019},
  url = {https://combinatorialpress.com/cn-articles/volume-234/bayesian-framework-for-the-rendezvous-problem-on-the-line/}
}

@article{HanEtAl2008,
  author = {Han, Qiaoming and Du, Donglei and Vera, Juan and Zuluaga, Luis F.},
  title = {Improved Bounds for the Symmetric Rendezvous Value on the Line},
  journal = {Operations Research},
  volume = {56}, number = {3}, pages = {772--782}, year = {2008},
  doi = {10.1287/opre.1070.0439}
}

@misc{Tanaka2026,
  author = {Tanaka, Toru},
  title = {Improved Lower and Upper Bounds for {Alpern}'s Symmetric Rendezvous Value on the Line},
  year = {2026}, month = dec,
  howpublished = {Lean formalization, Palomar Registry, entry {PALOMAR-2026-12-05-000052}, version 1},
  note = {Registered 5 December 2026},
  url = {https://palomar-registry.org/entry?id=PALOMAR-2026-12-05-000052&version=1}
}

@unpublished{Uthaisombut2006,
  author = {Uthaisombut, Patchrawat},
  title = {Symmetric Rendezvous Search on the Line Using Move Patterns with Different Lengths},
  year = {2006},
  note = {Working paper, Department of Computer Science, University of Pittsburgh},
  url = {https://citeseerx.ist.psu.edu/document?doi=822ee8c3d4a862f4e0126f29a44abf82b650d126&repid=rep1&type=pdf}
}

@mastersthesis{VanBerkum2015,
  author = {van Berkum, Yuri},
  title = {Lower Bounds on Rendezvous on the Line},
  school = {Tilburg University},
  type = {Master's thesis in Operations Research and Management Science},
  year = {2015}, month = feb,
  url = {https://arno.uvt.nl/show.cgi?fid=150598}
}

@article{NesetrilPoljak1985,
  author = {Ne{\v{s}}et{\v{r}}il, Jaroslav and Poljak, Svatopluk},
  title = {On the complexity of the subgraph problem},
  journal = {Commentationes Mathematicae Universitatis Carolinae},
  volume = {26},
  number = {2},
  pages = {415--419},
  year = {1985},
  url = {https://dml.cz/handle/10338.dmlcz/106381}
}

@article{Strassen1969,
  author = {Strassen, Volker},
  title = {Gaussian elimination is not optimal},
  journal = {Numerische Mathematik},
  volume = {13},
  pages = {354--356},
  year = {1969},
  doi = {10.1007/BF02165411}
}

@misc{LinialShoshani,
author={Linial, Nati and Shoshani, Ori},
title={Every Poset Has a Large Cut},
year={2025},
howpublished={arXiv:2507.12077},
url={https://arxiv.org/abs/2507.12077}
}

@article{Alpern2002,
  author = {Alpern, Steve},
  title = {Rendezvous Search: A Personal Perspective},
  journal = {Operations Research},
  year = {2002}, volume = {50}, number = {5}, pages = {772--795},
  doi = {10.1287/opre.50.5.772.363}
}

@misc{Georgiou2026,
  author = {Georgiou, Konstantinos},
  title = {New Methods for Symmetric Rendezvous on the Line:
           Improved Bounds and a Structural Result},
  year = {2026},
  howpublished = {arXiv:2612.32578v2},
  url = {https://arxiv.org/abs/2612.32578v2}
}

@misc{VerificationV5,
  author = {Alpern, Steve and Du, Donglei and Han, Qiaoming and Leone, Pierre},
  title = {Near-Tight Bounds for Symmetric Rendezvous on the Line
           Refute the 4.25 Conjecture: Verification Materials},
  year = {2027},
  howpublished = {Zenodo, version v5.1.0},
  url = {https://doi.org/10.5281/zenodo.25936955}
}
\endgroup
\end{document}